\documentclass[aps,prd,twocolumn,superscriptaddress,groupedaddress,showkeys,floatfix,nofootinbib]{revtex4}%
\usepackage{placeins}

\usepackage{subfig}
\usepackage{natbib}
\usepackage{mathtools}
\usepackage{scalerel}
\usepackage{graphicx}  
\usepackage{bm}        
\usepackage{tikz}
\usepackage{amssymb}   
\usepackage{lipsum}
\usepackage{caption}
\usepackage{lineno}
\usetikzlibrary{svg.path}
\usepackage{amsmath,array}
\usepackage{hyperref}
\hypersetup{
	colorlinks=true,
    citecolor = blue,
	linkcolor=blue,
	filecolor=magenta,      
	urlcolor=blue,
}
\DeclareCaptionJustification{justified}{\leftskip=0pt \rightskip=0pt \parfillskip=0pt plus 1fil}

\definecolor{orcidlogocol}{HTML}{A6CE39}
\tikzset{
    orcidlogo/.pic={
        \fill[orcidlogocol] svg{M256,128c0,70.7-57.3,128-128,128C57.3,256,0,198.7,0,128C0,57.3,57.3,0,128,0C198.7,0,256,57.3,256,128z};
        \fill[white] svg{M86.3,186.2H70.9V79.1h15.4v48.4V186.2z}
        svg{M108.9,79.1h41.6c39.6,0,57,28.3,57,53.6c0,27.5-21.5,53.6-56.8,53.6h-41.8V79.1z M124.3,172.4h24.5c34.9,0,42.9-26.5,42.9-39.7c0-21.5-13.7-39.7-43.7-39.7h-23.7V172.4z}
        svg{M88.7,56.8c0,5.5-4.5,10.1-10.1,10.1c-5.6,0-10.1-4.6-10.1-10.1c0-5.6,4.5-10.1,10.1-10.1C84.2,46.7,88.7,51.3,88.7,56.8z};
    }
}
\newcommand\orcidicon[1]{\href{https://orcid.org/#1}{\mbox{\scalerel*{
                \begin{tikzpicture}[yscale=-1,transform shape]
                \pic{orcidlogo};
                \end{tikzpicture}
            }{|}}}}

\begin{document}

\title{Constraints on interacting viscous dark matter in $w_0w_a$CDM Universe using DESI DR2, Pantheon+, cosmic chronometer, and CMB measurements}

\author{Vivekanand Mohapatra$^{\orcidicon{0000-0002-5816-5225}}$\,}
    \email[Email address: ]{vivekanandmohapatra@gmail.com} 
    \affiliation{Department of Physics, National Institute of Technology Meghalaya, Sohra, Meghalaya, India}

\author{Alekha C. Nayak$^{\orcidicon{0000-0001-6087-2490}}$\,}
    \email[Email address: ]{alekhanayak@nitm.ac.in}
    \affiliation{Department of Physics, National Institute of Technology Meghalaya, Sohra, Meghalaya, India}

\author{Gopal Kashyap$^{\orcidicon{0000-0001-9001-4905}}$\,}
    \email[Email address: ]{gopal.hari@vit.ac.in}
    \affiliation{Department of Physics, School of Advanced Sciences,
Vellore Institute of Technology, Vellore 632014, Tamil Nadu, India}


\begin{abstract}
We constrain a coupled dark sector in which dark matter (DM) endows a bulk viscosity and exchanges energy with dark energy (DE) through the non-linear kernel $Q=\beta H\rho_{dm}\rho_{de}/(\rho_{dm}+\rho_{de})$, with DE described either by the cosmological constant or by the Chevallier-Polarski-Linder (CPL) parametrization. The viscosity is modelled as a power law of the DM density with a free exponent. We analyse eight models obtained by activating and deactivating the interaction and the viscosity, using cosmic chronometers, DESI DR2 baryon acoustic oscillations, Pantheon+ supernovae calibrated with SH0ES Cepheid hosts, and the Planck 2018 cosmic microwave background distance priors. We then compare them through the Bayesian evidence computed with nested sampling. We also derive closed-form solutions for the interacting dark sector, and evaluate all early-Universe quantities with the DM density at recombination, imposing an explicit consistency criterion that keeps the pre-recombination physics to the standard cosmology. We find $w_0=-0.886\pm0.055$ and $w_a=-0.61^{+0.24}_{-0.21}$, a $2.65\sigma$ preference for dynamical DE. When the DE is considered to be the cosmological constant, the coupling is $\beta=-0.17^{+0.11}_{-0.10}$, a $1.6\sigma$ hint of energy flowing from DM to DE. With a CPL equation of state, however, the coupling remains unconstrained, since it is almost degenerate with the present-day DM density and $(w_0,w_a)$. Our main results report that the data weakly prefer DM viscosity, with an upper limit on the coefficient $\zeta_0<1.15\times10^{6}\,$Pa\,s ($95\%$ C.L.) for a viscous DM with a cosmological constant. The Bayesian evidence, on the other hand, prefers $\Lambda$CDM, weakly over the interacting and CPL models, and moderately over all viscous models.
\end{abstract}

                             
\maketitle
\section{Introduction}\label{sec:intro}

The standard $\Lambda$ cold dark matter ($\Lambda$CDM) model comprising six parameters explains a wide range of cosmological observations, including the formation of first galaxies \cite{Blumenthal:1984bp}, the accelerated expansion of the late Universe inferred from Type Ia supernovae (SNe~Ia) \cite{Riess:1998cb, Perlmutter:1998np}, and the anisotropies in the cosmic microwave background (CMB) \cite{Planck:2018vyg}. The $\Lambda$CDM model predicts that the dark sector makes up about $95\%$ of the present-day energy density: a pressureless, collisionless dark matter (DM) component that drives structure formation \cite{Bertone:2004pz}, and a cosmological constant $\Lambda$ that drives the late-time acceleration \cite{Copeland:2006wr}. However, both components are introduced phenomenologically while remaining undetected through non-gravitational means. Moreover, the cosmological constant suffers from well-known theoretical problems, namely the enormous discrepancy between its observed value and the vacuum energy expected from quantum field theory \cite{Weinberg:1988cp}, and the coincidence problem \cite{Zlatev:1998tr}.

While these remain cornerstones in the field of cosmology and particle physics, they have also been accompanied by observational tensions. The most significant one is the Hubble tension, which represents a $\sim5\sigma$ discrepancy between the Hubble constant inferred from the CMB within $\Lambda$CDM \cite{Planck:2018vyg} and the value measured with the Cepheid-calibrated distance ladder by the SH0ES collaboration \cite{Riess:2021jrx}, together with a disagreement on the amplitude of matter clustering $(f\sigma_8)$. See Refs.~\cite{DiValentino:2021izs, Perivolaropoulos:2021jda, Abdalla:2022yfr} for recent reviews. More recently, the baryon acoustic oscillation (BAO) measurements by the Dark Energy Spectroscopic Instrument (DESI) have reported a disagreement on dark energy. In particular, when the dark energy (DE) equation of state (EoS) is described by the Chevallier-Polarski-Linder (CPL) parametrisation \cite{Chevallier:2000qy, Linder:2002et}, the first data release (DR1) combined with CMB and SNe~Ia data showed a preference for a time-varying DE \cite{DESI:2024mwx}. Furthermore, depending on the SN sample, the second data release (DR2) strengthened it further to $2.8$--$4.2\sigma$ \cite{DESI:2025zgx, DESI:2025fii}. The CPL-based EoS is often expressed as $w = w_0+w_a(1-a)$, where $a$ is the scale factor, and $w_0$ and $w_a$ are free parameters. The preferred region, $w_0>-1$ and $w_a<0$, implies crossing the phantom region $( w=-1)$, which is difficult to realize with a single minimally coupled scalar field. This has renewed the interest in scenarios where the apparent evolution of DE could arise from new physics in the dark sector rather than from DE alone.

One of the proposed candidates is a non-gravitational interaction between DM and DE, first proposed in the context of coupled quintessence \cite{Wetterich:1994bg, Amendola:1999er} and originally motivated by the coincidence problem (see Refs.~\cite{Wang:2016lxa, Bolotin:2013jpa} for reviews). In interacting dark energy (IDE) models, the energy-momentum tensors of DM and DE are not separately conserved, and their exchange energy is described by a phenomenological kernel $Q$. Such models have been extensively studied as possible solutions to the $H_0$ tension \cite{DiValentino:2017iww, Yang:2018euj, DiValentino:2019ffd, Pan:2019gop}. The simplest kernels are linear in the DM or DE densities, such as $Q\propto H\rho_{dm}$ or $Q\propto H\rho_{de}$, where $H$, $\rho_{de}$, and $\rho_{dm}$ are the Hubble parameter, DE density, and DM density, respectively. However, these proposed kernels suffer from theoretical pathologies. For instance, $Q\propto\rho_{dm}$ leads to early-time large-scale instabilities of the DE perturbations \cite{Valiviita:2008iv, Gavela:2009cy}. Furthermore, several linear kernels drive one of the densities to negative values when energy flows from DM to DE \cite{Li:2013bya, vanderWesthuizen:2025nld}. On the contrary, non-linear kernels of the form $Q\propto H\rho_{dm}\rho_{de}/(\rho_{dm}+\rho_{de})$ tend to circumvent such instabilities \cite{Arevalo:2011hh, Li:2013bya}. The interaction vanishes whenever either density vanishes, and keeps both densities positive, making the interaction negligible at early times \cite{vanderWesthuizen:2025nld, vanderWesthuizen:2025mnw}.

The recently released DESI data have motivated a large number of new analyses on the IDE models. Following DESI DR1, authors in Ref.~\cite{Giare:2024smz} found a preference for an interaction indicating energy flow from DM to DE, and Ref.~\cite {Yang:2025boq} reported a deviation of the DM density from the standard $a^{-3}$ dilution in the same direction. However, analyses with DESI DR2, adopting different kernels, DE parametrisations, and data combinations have reported mild hints towards a non-zero coupling \cite{Silva:2025hxw, Shah:2025ayl, Pan:2025qwy, Li:2026xaz}. DESI DR2, Pantheon+, and cosmic chronometers in Refs.~\cite{Figueruelo:2026abc, vanderWesthuizen:2025nld} provided background-only constraints on linear and non-linear kernels, including the one adopted here, while authors in Ref.~\cite{Neumann:2026qpq} derived analytic solutions for linear kernels with a CPL EoS. However, an interaction and an evolving EoS can produce the same expansion history, since background observables constrain only the total energy-momentum tensor of the dark sector, and its split into DM and DE is not unique \cite{Kunz:2007rk}. This dark degeneracy has recently been revisited with DESI DR2 \cite{Petri:2025swg}, and authors in Ref.~\cite{Yang:2026vkc} showed that the evidence for an interaction weakens considerably when DE is allowed to evolve. Therefore, whether the DESI data point to an interacting or to an evolving dark sector is worth revisiting, which requires the interaction and the DE EoS to be constrained simultaneously.

On the other hand, an independent extension of the DM sector is its dissipative nature. In a homogeneous and isotropic Universe, the dissipative effect compatible with the cosmological principle is bulk viscosity, which acts as an effective negative pressure. In the Eckart theory, the bulk viscous pressure is proportional to the expansion rate of the fluid \cite{Eckart:1940te}. The Eckart theory is a first-order, non-causal theory, and its causal generalisation was further extended in the Israel-Stewart theory \cite{Israel:1979wp, Maartens:1996vi}. For the small viscosities considered here, and at the background level, the two theories give nearly identical expansion histories, and we adopt the Eckart description for simplicity. Bulk viscosity was first studied in the early Universe, where it can avoid the initial singularity or drive an inflationary phase \cite{Murphy:1973zz, Padmanabhan:1987dg, Zimdahl:1996ka}, and later as a mechanism for the late-time acceleration, either in a single unified viscous dark fluid that plays the role of both DM and DE \cite{Fabris:2005ts, Colistete:2007xi, Avelino:2008ph, Li:2009mf, Velten:2011bg, Gagnon:2011id, Yang:2019qza}, or as a viscous DM component~\cite{Maartens:1996vi, Brevik:2017msy}. Unified viscous models, however, struggle with the growth of structure, which motivated a viscous cold DM coexisting with a cosmological constant \cite{Velten:2012uv}. In that case, the background expansion allows a bulk viscosity $\zeta\lesssim10^{7}\,$Pa\,s, whereas the formation of dwarf galaxies requires a much smaller value, $\zeta\lesssim10^{-3}\,$Pa\,s \cite{Velten:2012uv, Velten:2013qna}.

The viscosity in dark matter may arise from DM self-interactions \cite{Atreya:2017pny}, or as an effective viscosity generated by the non-linear small-scale structure in the effective field theory of large-scale structure \cite{Blas:2015tla}. Viscous DM has also been proposed to alleviate the cosmological tensions: a small viscosity can reconcile the $\sigma_8$ and $H_0$ values inferred from Planck and large-scale structure data \cite{Anand:2017wsj}, and viscous dark fluids have been discussed in the context of the Hubble tension \cite{Elizalde:2020mfs}. Recent analyses with DESI DR2 have constrained a transient viscosity arising from the thermalisation of DM and radiation before recombination \cite{Velten:2025gub}, and a viscous cold DM with a power-law viscosity $\zeta\propto\rho_{dm}^{m}$ in a $\Lambda$-dominated Universe, using cosmic chronometers and BAO data, including DESI DR2, but without CMB data \cite{Villalobos:2025mdk}. In Ref.~\cite{Hernandez-Almada:2020ulm}, the authors studied the combination of bulk viscosity and a DM-DE interaction, with the same non-linear kernel adopted in this work, through a dynamical-system analysis and constrained only using observational Hubble data, reporting that the viscosity and the coupling are anti-correlated. In Ref.~\cite{Chander:2026abc}, the authors studied a viscous DM interacting with a decaying vacuum, in which the interaction is induced by a fixed deviation from the standard DM dilution law.

In this work, we constrain a coupled dark sector in which DM carries a bulk viscosity and exchanges energy with DE through the non-linear kernel $Q=\beta H\rho_{dm}\rho_{de}/(\rho_{dm}+\rho_{de})$, where $\beta$ is a coupling constant, with the dark energy described either by the cosmological constant or by the CPL parametrization. We then parametrized the bulk viscosity as a power law of the dark matter density with a free exponent, such that the epoch at which viscosity becomes relevant is determined by the data. To isolate the effect of each parameter, we analyze the eight models obtained by switching the interaction and the viscosity on and off, and analyze them with cosmic chronometers, DESI DR2 BAO, Pantheon+ SNe~Ia calibrated with the SH0ES Cepheid hosts, and the Planck 2018 distance priors. We compute the Bayesian evidence of each model with nested sampling, together with the Akaike Information Criterion (AIC) and Bayesian Information Criterion (BIC). For the interacting models without viscosity, we derive closed-form solutions for the DM and DE densities, and we show that the viscous DM evolution can be represented as a linear equation. Since the compressed CMB likelihood and the BAO sound horizon are calibrated on standard pre-recombination physics, we evaluate all early-Universe quantities with the DM density at recombination and impose an explicit early-Universe consistency criterion. This framework allows us to analyze two scenarios: (i) whether the DESI DR2 preference for dynamical DE survives in the presence of a DM-DE interaction and viscous dark matter; and (ii) how strongly the joint data constrains the DM viscosity.

The paper is organized as follows. In Sec.~\ref{sec:model}, we discuss the cosmological model, the interaction kernel, viscosity parametrization, and their solutions, together with the numerical implementation and the early-Universe consistency criterion. In Sec.~\ref{sec:data}, we describe the dataset, the likelihood, and the statistical methodology. In Sec.~\ref{sec:results}, we present our findings, discuss constraints, and the model comparison. Lastly, in Sec.~\ref{sec:conclusion}, we summarize our conclusions.

\section{The cosmological model}\label{sec:model}

\subsection{Background expansion}\label{subsec:background}

We study a spatially flat Universe described by the Friedmann--Lema\^{i}tre--Robertson--Walker (FLRW) metric,

\begin{equation}
    ds^2=-c^2dt^2+a^2(t)\,\delta_{ij}dx^idx^j~,   
\end{equation}

where $c$ and $a$ represent the speed of light in vacuum and the scale factor, respectively. It consists of dark matter and dark energy, together with radiation and baryons. The baryons and radiation follow the standard evolution and are separately conserved, so that their conservation equations are expressed as
\begin{equation}
\dot{\rho}_b+3H\rho_b = 0~, \qquad \dot{\rho}_r + 4H\rho_r = 0~,
\label{eq:cons_b_r}
\end{equation}
where $H= \dot{a}/a$, $\rho_b$, and $\rho_r$ are the Hubble parameter, the baryon and radiation energy densities, respectively, and an overdot denotes the derivative with respect to cosmic time. We can then express the solutions of Eq.~\eqref{eq:cons_b_r} as
\begin{equation}
\rho_b(a) = \rho_{b,0}\,a^{-3}~, \qquad \rho_r(a) = \rho_{r,0}\,a^{-4}~,
\end{equation}
where the subscript `0' denotes present-day quantities and we normalize $a_0=1$. In this work, we treat the physical baryon density $(\omega_b\equiv\Omega_b h^2)$ as a free parameter in all models discussed in later sections (see section~\ref{subsec:cmb}). The radiation density (photons and three massless neutrino species) is fixed through the redshift of matter-radiation equality, following the convention of Ref.~\cite{Zhai:2018vmm},
\begin{equation}
\Omega_r = \frac{\Omega_m}{1+z_{\rm eq}}~, \qquad z_{\rm eq} = 2.5\times 10^{4}\,\Omega_m h^2 \left(\frac{T_{\rm CMB}}{2.7255\,{\rm K}}\right)^{-4}~,
\label{eq:Omega_r}
\end{equation}
where $\Omega_m\equiv\Omega_b+\Omega_c$ is the matter density parameter, $\Omega_c$ is the DM density parameter, and $T_{\rm CMB}=2.7255\,$K at present day, and flatness fixes the present-day DE density parameter as $\Omega_{de,0}=1-(\Omega_b+\Omega_c+\Omega_r)$.

In the standard $\Lambda$CDM framework, DM is considered to be a collisionless, pressureless fluid. However, we consider DM endowed with bulk viscosity, which induces an effective (negative) pressure. Additionally, we consider a possible non-gravitational interaction between DM and DE. In such a scenario, the energy-momentum tensor of the DM fluid can be expressed as \cite{Eckart:1940te}
\begin{equation}
T^{(dm)}_{\mu\nu} = \rho_{dm} u_\mu u_\nu + \tilde{p}\,(g_{\mu\nu}+ u_\mu u_\nu)~,
\label{eq:Tmunu}
\end{equation}
where $g_{\mu\nu}$ represents the FLRW metric, $\rho_{dm}$ is the DM energy density, and $u_\mu$ is the four-velocity of the fluid. $\tilde{p} = p+\Pi$ is the sum of the equilibrium (kinetic) pressure of DM, $p$, and the bulk viscous pressure, $\Pi$. In Eckart's first-order theory of relativistic dissipative fluids \cite{Eckart:1940te}, the bulk viscous pressure is proportional to the expansion rate of the fluid, i.e.\ to the divergence of the four-velocity, $\Pi = -\zeta\,\nabla_\mu u^\mu$, where $\zeta\geq0$ is the bulk viscosity coefficient. Since $\nabla_\mu u^\mu = 3H$ in the FLRW background, we can write the bulk viscous pressure as $\Pi = -3\zeta H$. In such scenarios, the conservation equations for the dark matter fluid and dark energy deviate from the standard equations. So we write the Friedmann and modified continuity equations as
\begin{align}
H^2 &= \frac{8\pi G}{3}\left[\rho_{r,0}a^{-4} + \rho_{b,0}a^{-3} + \rho_{dm} + \rho_{de}\right]~, \label{eq:friedmann}\\
&\dot{\rho}_{dm} + 3H\rho_{dm} = 9H^2\zeta + Q~, \label{eq:cont_dm}\\
&\dot{\rho}_{de} + 3H\gamma_{de}\rho_{de} = -Q~, \label{eq:cont_de}
\end{align}
where $\gamma_{de}\equiv 1+w$, $w\equiv p_{de}/\rho_{de}$ is the DE EoS parameter, and $Q$ is the DM-DE interaction term. Notably, $Q>0$ and $Q<0$ correspond to an energy flow from DE to DM and DM to DE, respectively. The term $9H^2\zeta=-3H\Pi$ on the right-hand side of Eq.~\eqref{eq:cont_dm} is the viscous source, where $\zeta>0$ exerts a negative pressure and slows down the dilution of DM. Moreover, the total energy-momentum tensor is conserved, since the interaction term cancels between eqs.~\eqref{eq:cont_dm} and \eqref{eq:cont_de}, and the viscous term is part of the DM energy-momentum tensor.

Now, we can rewrite eqs.~\eqref{eq:cont_dm} and \eqref{eq:cont_de} in terms of $\ln a$,
\begin{eqnarray}
\frac{d\ln\rho_{dm}}{d\ln a} &= -3 + \frac{Q}{H\rho_{dm}} + \frac{9H\zeta}{\rho_{dm}}~, \label{eq:lna_dm}\\
\frac{d\ln\rho_{de}}{d\ln a} &= -3\gamma_{de} - \frac{Q}{H\rho_{de}}~, \label{eq:lna_de}
\end{eqnarray}
which define the effective EoS parameters $w^{\rm eff}_{dm} = -Q/(3H\rho_{dm}) - 3H\zeta/\rho_{dm}$ and $w^{\rm eff}_{de} = w + Q/(3H\rho_{de})$. These effective EoS parameters drive the evolution and remain sensitive to the background observables presented in section \ref{sec:data}. In the next sections, we discuss the DE and DM modifications in greater detail. 

\subsection{Dark energy}\label{subsec:de}

For the DE component, we consider two possible cases. In the first case, we set the EoS parameter $w=-1$--- here, $Q=0$ reduces the DE component to the cosmological constant $(\Lambda)$, whereas $Q\neq0$ describes an interacting vacuum whose energy density scales over cosmic time. In the second case, we consider a dynamical DE case by adopting the CPL parametrization \cite{Chevallier:2000qy, Linder:2002et},
\begin{equation}
w(a) = w_0 + w_a(1-a)~,
\label{eq:cpl}
\end{equation}
which has also been studied by the DESI collaboration \cite{DESI:2024mwx,DESI:2025zgx}. In the absence of DM-DE interaction, Eq.~\eqref{eq:cont_de} can take a closed-form solution
\begin{equation}
\frac{\rho_{de}(a)}{\rho_{de,0}} = a^{-3(1+w_0+w_a)}\exp\left[-3w_a(1-a)\right]~.
\label{eq:rho_de_cpl}
\end{equation}
Following the DESI collaboration \cite{DESI:2024mwx, DESI:2025zgx}, we further impose $w_0+w_a<0$ to ensure that DE remains subdominant at early times, since $w\to w_0+w_a$ for $a\to0$. We apply this restriction to all CPL models, so that they differ only through the interaction and viscous terms.

\subsection{Coupled dark sector}\label{subsec:coupled}

\subsubsection{Interaction kernel}\label{subsec:interaction}

The functional dependence of the interaction kernel is not uniquely determined, so we consider a phenomenological form.  The interaction term linear in DM and DE density has been studied extensively. For instance, $Q\propto\rho_{dm}$ leads to an early-time large-scale (non-adiabatic) instability of DE perturbations \cite{Valiviita:2008iv, Gavela:2009cy}, whereas $Q\propto\rho_{de}$ with energy flowing from DM to DE drives $\rho_{dm}$ to negative values in the future \cite{Li:2013bya}. In this work, we adopt a non-linear dependency \cite{Li:2013bya, Arevalo:2011hh}, which can be expressed as 
\begin{equation}
Q = \beta H\,\frac{\rho_{dm}\,\rho_{de}}{\rho_{dm}+\rho_{de}}~,
\label{eq:Q}
\end{equation}
where $\beta$ is a dimensionless coupling constant. It is worth noting that $\beta>0$ ($\beta<0$) corresponds to an energy flow from DE to DM (from DM to DE). Our consideration of $\beta$ is related to the coupling presented in Ref.~\cite{Li:2013bya} by a factor of three. Furthermore, the kernel in Eq.~\eqref{eq:Q} interpolates between the two linear cases. For instance, $Q \simeq \beta H \rho_{de}$ for $\rho_{dm}\gg\rho_{de}$, whereas for $\rho_{de}\gg\rho_{dm}$, $Q \simeq \beta H \rho_{dm}$. When DE is subdominant during the matter-domination era, the kernel becomes $Q\propto \rho_{de}$, making the interaction negligible before recombination and at early times. Moreover, when DE starts dominating in the future, the interaction kernel becomes $Q\propto\rho_{dm}$, thereby preventing $\rho_{dm}$ from becoming negative. More generally, because $Q\to0$ whenever either density vanishes, neither $\rho_{dm}$ nor $\rho_{de}$ can cross zero, in contrast to several linear kernels \cite{vanderWesthuizen:2025nld}.

Let us now examine the closed-form solution to the interacting models. We substitute the interaction kernel from Eq.~\eqref{eq:Q} into eqs.~\eqref{eq:lna_dm} and \eqref{eq:lna_de} and set $\zeta = 0$, 
\begin{eqnarray} 
\frac{d\ln\rho_{dm}}{d\ln a} &= -3 + \beta\,\frac{\rho_{de}}{\rho_{dm}+\rho_{de}} ~, \label{eq:dm_final}\\
\frac{d\ln\rho_{de}}{d\ln a} &= -3\gamma_{de} - \beta\,\frac{\rho_{dm}}{\rho_{dm}+\rho_{de}}~. \label{eq:de_final}
\end{eqnarray}
The closed-form solution to the above equations can be obtained by defining a parameter $r(a) = \rho_{dm}/\rho_{de}$, thereby redefining the above equations in terms of $r(a)$ and its solution as

\begin{eqnarray} 
    \frac{d \ln r}{d \ln a} &= 3\gamma_{de}+\beta -3~,\label{eq:ln_r}\\ \nonumber r(a) &= r_0\exp\left[\int_1^a \{3\gamma_{de}+\beta -3\}a^{-1}~da'\right]~. 
\end{eqnarray}

Now, substituting the solution from Eq. \eqref{eq:ln_r} into equations \eqref{eq:dm_final} and \eqref{eq:de_final} gives a generalized solution to DE and DM evolution as

\begin{eqnarray} 
    \frac{\rho_{de}}{\rho_{de,0}} &= \exp\left[-\int_1^a \left\{3\gamma_{de}+\beta \frac{r}{1+r}\right\}\frac{da'}{a'}\right]~,\\ \nonumber \frac{\rho_{dm}}{\rho_{dm,0}} &= a^{-3}\exp\left[\beta\int_1^a \frac{1}{1+r}\frac{da'}{a'}\right]~.
\end{eqnarray}
Since we consider both vanilla $\Lambda$CDM and CPL parameterization, the evolution of $\rho_{de}$ depends on $\gamma_{de}$, which vanishes for $\Lambda$CDM and equals $1+w_0+w_a(1-a)$ for CPL. Therefore, the evolution of DE and DM densities for the $\Lambda$CDM case can be expressed as \cite{vanderWesthuizen:2025mnw}

\begin{eqnarray} 
    \frac{\rho_{de}}{\rho_{de,0}} &= \left[\frac{1+r_0}{1+r_0a^{\beta-3}}\right]^{\frac{\beta}{\beta - 3}}~,\quad \text{and} \\ \nonumber \frac{\rho_{dm}}{\rho_{dm,0}} &= a^{\beta - 3} \left[\frac{1+r_0}{1+r_0a^{\beta-3}}\right]^{\frac{\beta}{\beta - 3}}~, 
\end{eqnarray}
where $r_0 = \rho_{dm,0}/\rho_{de,0}$. We observe that $\beta < 3$ is allowed, as $\beta \geq 3$ yields unphysical solutions. Similarly, $r(a)$ for the CPL case can be expressed as

\begin{equation}
    r(a) = r_0 a^{3(w_0+w_a)+\beta}e^{3w_a(1-a)}~,
\end{equation}
thereby resulting in $\rho_{de}$ and $\rho_{dm}$ evolution, which can be expressed as

\begin{eqnarray} 
    \frac{\rho_{de}}{\rho_{de,0}} &= a^{-3(1+w_0+w_a)}~e^{-3w_a(1-a)}~
\exp\left[-\beta\mathcal{A}\right]~, \\ \nonumber \mathcal{A} & \equiv \int_1^a\frac{r(a')}{1+r(a')}\frac{da'}{a'}~,
\quad\text{and}\quad \rho_{dm} = \rho_{de}(a)\,r(a)~.
\end{eqnarray}
respectively, restricting $\beta<-3(w_0+w_a)$. Non-linear kernels of this type have recently been studied with DESI DR2 data in Refs.~\cite{vanderWesthuizen:2025nld, Figueruelo:2026abc}.

\subsubsection{Bulk viscosity}\label{subsec:viscosity}

Following Refs.~\cite{Velten:2011bg, Velten:2012uv, Bhatt:2019qbq}, we parametrize the bulk viscosity coefficient as a power law of the DM energy density, expressed as

\begin{equation}
\zeta = \frac{\xi}{8\pi G}\left(\frac{\rho_{dm}}{\rho_{dm,0}}\right)^{s}~,
\label{eq:zeta}
\end{equation}

where $\xi = 8\pi G\zeta_0$ is a free parameter in the units of $[\rm eV]$ that sets the present-day viscosity, and the exponent $(s)$ drives the dependency of dark matter density. Since the values of $\xi$ relevant to the late-time expansion are of the order of $10^{-34}\,$eV, we sample a dimensionless viscosity parameter $\tilde{\xi}$, defined through
\begin{equation}
    \xi = \tilde{\xi}\times 10^{-34}\,{\rm eV}~,
    \label{eq:xitilde}
\end{equation}
such that in units of $H_0 = 2.13\times10^{-33}\,h\,$eV, the combination entering the evolution equations become $3\xi/H_0 \simeq 0.141\,\tilde{\xi}/h$. We can observe that in SI units, $\zeta_0 = \xi c^2/8\pi G$, and $\tilde{\xi}=1$ corresponds to $\zeta_0\simeq 8\times10^{6}\,$Pa\,s. This is comparable to the upper bound $\zeta\lesssim10^{7}\,$Pa\,s that Velten and Schwarz obtained from background-only analysis~\cite{Velten:2012uv}. Our prior range $\tilde{\xi}\in[0,1]$ therefore covers the range allowed by the background expansion, whereas the much stronger bound from the formation of dwarf galaxies, $\zeta\lesssim10^{-3}\,$Pa\,s \cite{Velten:2012uv}, relies on the non-linear growth of viscous DM perturbations \cite{Velten:2013qna}, which is beyond the scope of this work. We can rewrite the evolution of $\rho_{dm}$ in Eq. \eqref{eq:lna_dm} without the interacting term as

\begin{equation}
    \frac{d \ln \rho_{dm}}{d \ln a} = -3 + \frac{9\xi H(a)}{8\pi G\rho_{dm,0}^{s}}\rho_{dm}^{s-1}~,
\end{equation}
while the evolution of $\rho_{de}$ follows Eq. \eqref{eq:rho_de_cpl}. A simple linear form of the above equation can be obtained by substituting $u = \rho_{dm}^{(1-s)}$. This substitution rewrites the above equation as

\begin{equation}
    \frac{du}{dN} + 3(1-s)\,u = (1-s)\,K\,H(a)~,
\end{equation}
where $K = 9\xi/8\pi G\rho_{dm,0}^s$, and $N \equiv \ln a$. A solution to this equation is obtained by multiplying an integrating factor $a^{3(1-s)}$ throughout the equation, resulting in 

\begin{eqnarray} 
    \rho_{dm} = \rho_{dm,0}a^{-3}&\Bigg[1+(1-s)\frac{3\xi}{H_0\Omega_{dm,0}}\times \\ \nonumber &\int_1^a E(a') a'^{(2-3s)}~da'\Bigg]^{1/(1-s)}~,
\end{eqnarray}
where $E(a) = H(a)/H_0$, and $\Omega_{dm,0}$ is the present-day dark matter density parameter. The exponent $s$ controls the epoch at which viscosity is relevant. The ratio of the viscous source to the Hubble dilution term scales as $H\rho_{dm}^{s-1}$, i.e.,\ as $a^{3(1/2-s)}$ during matter domination and as $a^{1-3s}$ during radiation domination. Hence, for $s<1/2$ the viscous effects decay towards the past and become important only at late times, whereas for $s=1/2$ the effect remains constant throughout matter domination, and for $1/3<s\leq 1/2$ it grows during radiation domination. We therefore restrict $s\in[0,0.5]$ to study the effect of viscosity at the late-time evolution. 

Our framework closely aligns with the study reported in Ref.~\cite{Chander:2026abc}, where the authors considered DM interacting with a decaying vacuum. In that work, the interaction is induced by imposing a deviation from the standard dilution law $(\rho_{dm}\propto a^{-3+\epsilon})$, which corresponds to an effective linear interaction $Q\propto\epsilon H\rho_{dm}$, and the bulk viscosity is a power law of the DM density with a fixed exponent. Our model differs in three aspects: (i) the DM density is dynamical and is obtained by integrating Eqs.~\eqref{eq:dm_final} and \eqref{eq:de_final}; (ii) the non-linear kernel of Eq.~\eqref{eq:Q} is suppressed at early times; and (iii) the viscosity exponent $s$ is a free parameter, and DE is allowed to evolve through the CPL parametrization. In the next section we summarize the models studied in this work.

\subsection{Model hierarchy}\label{subsec:hierarchy}

To isolate the effect of each term, we analyse the eight models obtained by combining the DE EoS ($w=-1$ or CPL) with or without interaction ($\beta$) and with or without bulk viscosity ($\tilde{\xi},s$). Since the CPL model extends the $\Lambda$CDM model with a modified EoS, all other models are essentially extensions of these two models. We summarize the corresponding free parameters considered for the studied models in Table~\ref{tab:models}. Notably, the exponent $s$ is unconstrained and is therefore kept fixed when $\tilde{\xi}=0$. All models share the base parameters $\{h,\Omega_c,\omega_b,M_0\}$, where $h\equiv H_0/(100\,{\rm km\,s^{-1}\,Mpc^{-1}})$ and $M_0$ is the absolute magnitude of SNe~Ia (see Sec.~\ref{subsec:sn}). 

\begin{table*}
\centering
\caption{The hierarchy of models analysed in this work.}
\begin{tabular}{llll}
\hline
Class & Model & Interaction / viscosity & Free parameters \\
\hline
Vanilla & $\Lambda$CDM & $\beta=0$, $\tilde{\xi}=0$ & $h,\ \Omega_c,\ \omega_b,\ M_0$ \\
 & $w_0w_a$CDM & $\beta=0$, $\tilde{\xi}=0$ & $h,\ \Omega_c,\ \omega_b,\ M_0,\ w_0,\ w_a$ \\
Pure interacting & I$\Lambda$CDM & $\beta\neq0$, $\tilde{\xi}=0$ & $\Lambda$CDM, $\beta$ \\
 & I$w_0w_a$CDM & $\beta\neq0$, $\tilde{\xi}=0$ & $w_0w_a$CDM, $\beta$ \\
Pure viscous & V$\Lambda$CDM & $\beta=0$, $\tilde{\xi}\neq0$ & $\Lambda$CDM, $\tilde{\xi},\ s$ \\
 & V$w_0w_a$CDM & $\beta=0$, $\tilde{\xi}\neq0$ & $w_0w_a$CDM, $\tilde{\xi},\ s$ \\
Interacting viscous & IV$\Lambda$CDM & $\beta\neq0$, $\tilde{\xi}\neq0$ & $\Lambda$CDM, $ \beta,\ \tilde{\xi},\ s$ \\
 & IV$w_0w_a$CDM & $\beta\neq0$, $\tilde{\xi}\neq0$ & $w_0w_a$CDM, $\beta,\ \tilde{\xi},\ s$ \\
\hline
\end{tabular}
\label{tab:models}
\end{table*}

\subsection{Numerical implementation and early-universe consistency}\label{subsec:numerics}

The coupled models in Eqs.~\eqref{eq:lna_dm} and \eqref{eq:lna_de} have no closed-form solution, so we integrate them numerically. We evolve the variables $y_i\equiv\ln(\rho_i/\rho_{\rm crit,0})$, $i\in\{dm,de\}$, as functions of $\ln a$, where $\rho_{\rm crit,0} = 3H_0^2/8\pi G$ is the present-day critical density, to restrict the dark matter and dark energy density values to be positive. The initial conditions are set today, $y_{dm}(0)=\ln\Omega_c$ and $y_{de}(0)=\ln\Omega_{de,0}$, and the system is integrated backward to $z=10^{5}$. For the uncoupled models, we use the closed-form solutions presented in the earlier sections.

Since we use compressed early-Universe information, namely the Planck distance priors and the DESI fitting formula for the sound horizon (see section~\ref{sec:data}), we must ensure that the pre-recombination physics in our models remains unaffected. Recent work has shown that compressed CMB likelihoods calibrated in $\Lambda$CDM remain accurate for late-time DE extensions that preserve the DM background evolution, but fail when the DM sector acquires a non-standard evolution \cite{Pedrotti:2026ncd} (see also Ref.~\cite{Chen:2018dbv}). We therefore impose the following early-universe consistency criterion, and reject all parameter points for which
\begin{equation}
\max_{z_*\leq z\leq10^{4}}\left|\frac{a^{3}\rho_{dm}(z)}{a_*^{3}\rho_{dm}(z_*)}-1\right| > 0.01~,
\label{eq:criterion}
\end{equation}
where $z_*\simeq1050$ is the redshift of photon decoupling. That is, we require the comoving dark matter density to be constant to within $1\%$ between $z=10^{4}$ and recombination. Moreover, all early-Universe quantities, namely $z_*$, the shift parameter $R$, the sound horizon at decoupling $r_s(z_*)$, and the sound horizon at the drag epoch $r_d$, are evaluated with the physical matter density at the corresponding epoch, $\omega_m(z_\star)\equiv\omega_b+a^3\rho_{dm}/\rho_{\rm crit,0}\,h^2|_{z_\star}$, rather than with its present-day value. The sound-horizon integral uses the actual DM history obtained from the numerical solution. In this way, the interaction and viscous terms affect the observables only through the late-time expansion history, and the mapping between $\omega_m$ at recombination and the early-Universe observables follows standard evolution. Notably, the compressed likelihood does not retain any information carried by perturbations; therefore, CMB-based constraints reported here apply only to the background cosmology.

\section{Data and Methodology}\label{sec:data}

\subsection{Cosmic chronometers}\label{subsec:cc}

The cosmic chronometer (CC) method \cite{Jimenez:2001gg} measures the Hubble parameter directly from the differential age evolution of passively evolving, massive, early-type galaxies,
\begin{equation}
H(z) = -\frac{1}{1+z}\frac{dz}{dt}~,
\label{eq:cc}
\end{equation}
without assuming a cosmological model; see Ref.~\cite{Moresco:2022phi} for a review. We use the compilation of 31 CC measurements\footnote{A compilation of the 31 CC measurements can be found in \url{https://github.com/aCosmicDebugger/Galaxy-Clusters-Cosmic-Chronometers-EEP/blob/main/CosmicChronometersData.csv}} in the redshift range $0.07\lesssim z\lesssim1.965$ \cite{Jimenez:2003iv,Simon:2004tf,Stern:2009ep,Moresco:2012jh,Zhang:2012mp,Moresco:2015cya,Moresco:2016mzx,Ratsimbazafy:2017vga}. The corresponding $\chi^2$ is
\begin{equation}
\chi^2_{\rm CC} = \sum_{i=1}^{31}\frac{\left[H_{\rm obs}(z_i)-H_{\rm th}(z_i;\boldsymbol{\theta})\right]^2}{\sigma_{H,i}^2}~,
\label{eq:chi2_cc}
\end{equation}
where $H_{\rm obs}(z_i)$ and $\sigma_{H,i}$ are the measured values and their uncertainties, respectively, $H_{\rm th}=H_0E(z)$ is the model prediction, and $\boldsymbol{\theta}$ denotes the vector of free parameters. We treat the measurements as uncorrelated, and therefore do not include the correlated systematic uncertainties arising from stellar population synthesis modelling \cite{Moresco:2020fbm}.

\subsection{Baryon acoustic oscillations}\label{subsec:bao}

We use the baryon acoustic oscillation (BAO) measurements from the second data release (DR2) of the Dark Energy Spectroscopic Instrument (DESI) \cite{DESI:2025zgx}. These comprise 13 measurements obtained from the bright galaxy sample (BGS), luminous red galaxies (LRG), emission line galaxies (ELG), quasars (QSO), and the Lyman-$\alpha$ forest, at effective redshifts $z_{\rm eff}=\{0.295,\,0.510,\,0.706,\,0.934,\,1.321,\,1.484,\, 2.330\}$. The observables are $D_V/r_d$ at $z_{\rm eff}=0.295$, and $D_M/r_d$ and $D_H/r_d$ in the remaining six bins, where
\begin{eqnarray}
D_M(z) &= c\int_0^z\frac{dz'}{H(z')}~, \qquad D_H(z) = \frac{c}{H(z)}~, \label{eq:bao_distances} \\ \nonumber D_V(z) &= \left[z\,D_M^2(z)\,D_H(z)\right]^{1/3}~,
\end{eqnarray}
are the transverse comoving distance, the Hubble distance, and the angle-averaged distance, respectively. The sound horizon $(r_d)$ at the baryon drag epoch, $z_d$, is defined as
\begin{eqnarray} 
    r_d &= \int_{z_d}^{\infty}\frac{c_s(z)}{H(z)}\,dz~, \label{eq:rd_integral_eqn} \\ \nonumber c_s(z) &= \frac{c}{\sqrt{3\left[1+\dfrac{3\rho_b(z)}{4\rho_\gamma(z)}\right]}} = \frac{c}{\sqrt{3\left[1+\dfrac{\mathcal{R}_b}{1+z}\right]}}~, 
\end{eqnarray}
where $c_s$ is the sound speed of the photon--baryon fluid, $\rho_\gamma$ is the photon energy density, and $\mathcal{R}_b\equiv 31500\,\omega_b\,(T_{\rm CMB}/2.7255\,{\rm K})^{-4}$, so that $3\rho_b/(4\rho_\gamma)=\mathcal{R}_b/(1+z)$. In practice, following the DESI collaboration \cite{DESI:2024mwx,DESI:2025zgx}, we evaluate $r_d$ with the fitting formula of Ref.~\cite{Brieden:2022heh},
\begin{equation}
    r_d = 147.05\,{\rm Mpc}\left(\frac{\omega_m}{0.1432}\right)^{-0.23}\left(\frac{N_{\rm eff}}{3.04}\right)^{-0.1}\left(\frac{\omega_b}{0.02236}\right)^{-0.13}~,
\label{eq:rd_fit}
\end{equation}

with $N_{\rm eff}=3.044$. Here $\omega_m$ is evaluated with the matter density at the drag epoch, $z_d\simeq1060$, as described in section~\ref{subsec:numerics}. This formula is calibrated on standard pre-recombination physics, so its use is justified by the early-universe consistency criterion of Eq.~\eqref{eq:criterion}. The corresponding $\chi^2$ is
\begin{align}
\chi^2_{\rm BAO} = \Delta\boldsymbol{D}^{T}\,\mathbf{C}^{-1}_{\rm BAO}\,\Delta\boldsymbol{D}~,
\label{eq:chi2_bao}
\end{align}
where $\Delta\boldsymbol{D}$ is the difference between the measured and predicted BAO observables, and $\mathbf{C}_{\rm BAO}$ is the covariance matrix provided by the DESI collaboration\footnote{\url{https://github.com/CobayaSampler/bao_data/tree/master/desi_bao_dr2}}, which includes the correlations between $D_M/r_d$ and $D_H/r_d$ within each redshift bin.

\subsection{Cosmic microwave background}\label{subsec:cmb}

For the cosmic microwave background (CMB), we use the Planck 2018 distance priors \cite{Zhai:2018vmm} (see also Ref.~\cite{Chen:2018dbv}), which compress the information on the background expansion contained in the CMB temperature and polarisation spectra into the shift parameter $R$, the acoustic scale $l_a$, and the physical baryon density $\omega_b$,
\begin{equation}
R \equiv \frac{\sqrt{\Omega_m H_0^2}}{c}\,D_M(z_*)~, \qquad l_a \equiv \pi\,\frac{D_M(z_*)}{r_s(z_*)}~,
\label{eq:R_la}
\end{equation}
where $r_s(z_*)$ is the comoving sound horizon at photon decoupling, given by Eq.~\eqref{eq:rd_integral_eqn} with the lower integration limit replaced by $z_*$. 
We compute the photon decoupling redshift with the fitting formula provided in Ref. \cite{Hu:1995en},
\begin{align}
z_* = 1048\left[1+0.00124\,\omega_b^{-0.738}\right]\left[1+g_1\,\omega_m^{g_2}\right]~,
\label{eq:zstar}
\end{align}
where
\begin{align}
g_1 = \frac{0.0783\,\omega_b^{-0.238}}{1+39.5\,\omega_b^{0.763}}~, \qquad g_2 = \frac{0.560}{1+21.1\,\omega_b^{1.81}}~.
\end{align}
The $\chi^2$ for the CMB is then
\begin{eqnarray} 
\chi^2_{\rm CMB} &= \Delta\boldsymbol{Y}^{T}\,\mathbf{C}^{-1}_{\rm CMB}\,\Delta\boldsymbol{Y}~, \label{eq:chi2_cmb}\\ \nonumber \Delta\boldsymbol{Y} &= \left(R-1.74963,\ l_a-301.80845,\ \omega_b-0.02237\right)~,
\end{eqnarray}
where the mean values and the covariance matrix $\mathbf{C}_{\rm CMB}$ correspond to the flat-Universe case studied in Ref.~\cite{Zhai:2018vmm}. We sample $\omega_b$ instead of fixing it to its mean value such that all three components of $\Delta\boldsymbol{Y}$ contribute: the third term constrains $\omega_b$ directly, while $\omega_b$ also enters $R$ and $l_a$ through $z_*$, $\omega_m$, and the baryonic contribution in $r_s(z_*)$. Fixing $\omega_b$ at the mean of the prior would instead reduce Eq.~\eqref{eq:chi2_cmb} to the conditional distribution of $(R,l_a)$ at that value of $\omega_b$. Because $R$ and $l_a$ are correlated with $\omega_b$ (correlation coefficients $-0.62$ and $-0.38$), this would underestimate their uncertainties. As discussed in section~\ref{subsec:numerics}, the interaction and viscous terms are negligible before recombination for all parameter points that satisfy Eq.~\eqref{eq:criterion}, and we compute the early-Universe quantities using the recombination-era matter density. The Planck distance priors are therefore justified at the background level \cite{Pedrotti:2026ncd}.

\subsection{Type Ia supernovae}\label{subsec:sn}

We use the Pantheon+ compilation \cite{Scolnic:2021amr}, which consists of 1701 light curves of 1550 spectroscopically confirmed Type Ia supernovae (SNe~Ia) in the redshift range $0.001\lesssim z\lesssim2.26$, together with the corresponding cosmological likelihood \cite{Brout:2022vxf}. The observed distance modulus of the $i^{\rm th}$ SN is defined as
\begin{equation}
\mu_i = m_{B,i}^{\rm corr} - M_0~,
\label{eq:mu_obs}
\end{equation}
where $m_{B,i}^{\rm corr}$ is the standardised apparent magnitude in the $B$ band, corrected for the light-curve stretch, the color, the host-galaxy mass step and selection biases \cite{Scolnic:2021amr,Brout:2022vxf}. The $M_0$ represents absolute magnitude, which we treat as a free parameter. The theoretical distance modulus is defined as
\begin{eqnarray} 
\mu_{\rm th}(z_{\rm HD},z_{\rm hel}) &= 5\log_{10}\left[\frac{d_L(z_{\rm HD},z_{\rm hel})}{\rm Mpc}\right] + 25~, \label{eq:mu_th}\\ \nonumber d_L &= (1+z_{\rm hel})\,c\int_0^{z_{\rm HD}}\frac{dz'}{H(z')}~,
\end{eqnarray}
where $z_{\rm HD}$ is the Hubble-diagram redshift, i.e.\ the CMB-frame redshift corrected for peculiar velocities, and $z_{\rm hel}$ is the heliocentric redshift. Furthermore, the measurement of $M_0$ and $H_0$ can be degenerate; therefore, we include SNe in galaxies that host Cepheids observed by the SH0ES collaboration to break the degeneracy \cite{Riess:2021jrx}. For these calibrators, the model distance modulus is replaced by the Cepheid-based distance modulus $(\mu_i^{\rm Ceph})$, so the residual vector and $\chi^2$ can now be expressed as
\begin{equation}
\Delta\mu_i =
\begin{cases}
\mu_i - \mu_i^{\rm Ceph}~, & i\in\text{Cepheid hosts}~,\\
\mu_i - \mu_{\rm th}(z_i)~, & \text{otherwise}~,
\end{cases}
\label{eq:dmu}
\end{equation}
and
\begin{equation}
\chi^2_{\rm SN} = \Delta\boldsymbol{\mu}^{T}\,\mathbf{C}^{-1}_{\rm SN}\,\Delta\boldsymbol{\mu}~,
\label{eq:chi2_sn}
\end{equation}
where $\mathbf{C}_{\rm SN}$ is the full statistical and systematic covariance matrix\footnote{\url{https://github.com/CobayaSampler/sn_data/tree/master/PantheonPlus}} Ref.~\cite{Brout:2022vxf}. 

\subsection{Total likelihood and parameter inference}\label{subsec:likelihood}

Assuming that all the datasets are independent, the total $\chi^2$ is defined as
\begin{equation}
\chi^2_{\rm tot} = \chi^2_{\rm CC} + \chi^2_{\rm BAO} + \chi^2_{\rm CMB} + \chi^2_{\rm SN}~,
\label{eq:chi2_tot}
\end{equation}
and the corresponding likelihood will be $\mathcal{L}(\boldsymbol{\theta})\propto\exp(-\chi^2_{\rm tot}/2)$. We sample the posterior distribution with the nested sampling algorithm using \texttt{PolyChord} \cite{Handley:2015fda,Handley:2015vkr}, and calculate the Bayesian evidence for model comparison. We consider flat priors for all the free parameters listed in Table~\ref{tab:priors}. The prior on $\omega_b$ is wide compared with its CMB constraint, $\sigma(\omega_b)\simeq1.5\times10^{-4}$ \cite{Zhai:2018vmm}, and is common to all models, so its width cancels in the Bayes factors of section~\ref{subsec:ic}. Furthermore, we impose $w_0+w_a<0$ in the CPL models and the early-universe consistency criterion defined in  Eq.~\eqref{eq:criterion} on all models. A sampled parameter that violates either condition is assigned zero likelihood. The nested-sampling choice (\texttt{n\_{live}}) and the number of slice-sampling repeats (\texttt{n\_{repeat}}) are described in section~\ref{sec:results}.

\begin{table}[t]
\centering
\caption{Flat priors on the free parameters.}
\begin{tabular}{lc}
\hline
Parameter & Prior \\
\hline
$h$ & $\mathcal{U}[0.50,\,0.90]$ \\
$\Omega_c$ & $\mathcal{U}[0.10,\,0.50]$ \\
$\omega_b$ & $\mathcal{U}[0.018,\,0.026]$ \\
$M_0$ & $\mathcal{U}[-19.5,\,-19.0]$ \\
$w_0$ & $\mathcal{U}[-3,\,1]$ \\
$w_a$ & $\mathcal{U}[-3,\,2]$ \\
$\beta$ & $\mathcal{U}[-3,\,3]$ \\
$\tilde{\xi}$ & $\mathcal{U}[0,\,1]$ \\
$s$ & $\mathcal{U}[0,\,0.5]$ \\
\hline
\end{tabular}

\label{tab:priors}
\end{table}

\subsection{Information criterion}\label{subsec:ic}

To assess whether the data favour the interacting and/or viscous extensions over $\Lambda$CDM, we compute the Bayesian evidence of each model $\mathcal{M}$, which can be expressed as
\begin{equation}
\mathcal{Z} \equiv P(\boldsymbol{D}|\mathcal{M}) = \int\mathcal{L}(\boldsymbol{D}|\boldsymbol{\theta},\mathcal{M})\,\pi(\boldsymbol{\theta}|\mathcal{M})\,d\boldsymbol{\theta}~,
\label{eq:evidence}
\end{equation}
where $\boldsymbol{D}$ denotes the data and $\pi(\boldsymbol{\theta}|\mathcal{M})$ the prior. The evidence is the likelihood averaged over the prior volume. It therefore automatically penalises additional parameters that do not improve the fit, and depends on the prior ranges. For two models $\mathcal{M}_i$ and $\mathcal{M}_j$ with equal prior probabilities, the ratio of their posterior probabilities is given by the Bayes factor,
\begin{equation}
\ln\mathcal{B}_{ij} = \ln\mathcal{Z}_i - \ln\mathcal{Z}_j~.
\label{eq:bayes_factor}
\end{equation}

Note that we quote $\ln\mathcal{B}_{i,\Lambda{\rm CDM}}$ for each model relative to $\Lambda$CDM; thus, a positive value indicates a preference for model $i$ over $\Lambda$CDM. The strength of Bayesian evidence can be interpreted using the Jeffreys scale \cite{Trotta:2008qt, Kass:1995loi}, which states that values of $|\ln\mathcal{B}_{ij}|<1$ indicate inconclusive evidence, $1\leq|\ln\mathcal{B}_{ij}|<2.5$ indicate weak evidence, $2.5\leq|\ln\mathcal{B}_{ij}|<5$ indicate moderate evidence, and $|\ln\mathcal{B}_{ij}|\geq5$ indicate strong evidence in favour of one model over the other. The sign of $\ln\mathcal{B}_{ij}$ determines which model is favoured: a positive value favours $M_i$, whereas a negative value favours $M_j$. 

For completeness, we also report the Akaike information criterion (AIC) \cite{Akaike:1974vps} and the Bayesian information criterion (BIC) \cite{Schwarz:1978tpv},
\begin{equation}
{\rm AIC} = \chi^2_{\rm min} + 2k~, \qquad {\rm BIC} = \chi^2_{\rm min} + k\ln N~,
\label{eq:aic_bic}
\end{equation}
where $\chi^2_{\rm min}$ is the minimum of Eq.~\eqref{eq:chi2_tot}, $k$ is the number of free parameters, and $N$ is the number of data points. When we calculate $\Delta{\rm AIC}$ and $\Delta{\rm BIC}$ relative to $\Lambda$CDM, negative values indicate a preference for the extended model. Unlike the Bayesian evidence, these criteria depend only on the best fit and on the number of parameters, not on the prior volume, so they provide a complementary, prior-independent assessment.

\section{Results and discussion}\label{sec:results}

In this section, we present the constraints on the eight models, shown in Table~\ref{tab:models}, obtained from the joint CC+SN+BAO+CMB likelihood as described in Eq.~\eqref{eq:chi2_tot}. We use \texttt{PolyChord} with $\texttt{n\_{live}}=500$ live points and $\texttt{n\_{repeat}}=10\,n_{\rm dim}$ slice-sampling repeats, where $n_{\rm dim}$ is the number of free parameters of the model ($4\leq n_{\rm dim}\leq9$).In addition to the sampled free parameters, we also derived the following parameters: $H_0$, the present-day physical DM density $\Omega_c h^2$, the physical DM density at recombination $\Omega_c h^2|_{\rm rec}$, $\Omega_{de}$, and $r_d$. For the viscous models, we evaluate $3\xi/H_0$ and $\zeta_0$ for each posterior sample. The marginalised constraints are summarised in Tables~\ref{tab:constraints_lcdm} and \ref{tab:constraints_cpl}, and the model comparison in Table~\ref{tab:comparison}. Since the total likelihood includes normalisation constants, we discuss the differences in $\chi^2_{\rm min}$ with respect to $\Lambda$CDM, together with the CMB contribution $\chi^2_{\rm CMB}$ at the best fit.

\begin{table*}
\centering
\caption{Marginalised constraints on the $\Lambda$CDM-based models from CC+SN+BAO+CMB. We quote posterior means with $68\%$ credible intervals, except for $\tilde{\xi}$, $s$, $3\xi/H_0$ and $\zeta_0$. Their posteriors peak at the lower edge of the prior, so for these parameters we quote $95\%$ upper limits. $\Omega_c h^2$ is the present-day physical DM density, and $\Omega_c h^2|_{\rm rec}\equiv a^3\rho_{\rm dm}h^2/\rho_{\rm crit,0}$ is its comoving value at recombination, which is fixed by the CMB distance prior.}
\begin{tabular}{lcccc}
\hline
Parameter & $\Lambda$CDM & I$\Lambda$CDM & V$\Lambda$CDM & IV$\Lambda$CDM \\
\hline
$H_0\,[{\rm km\,s^{-1}\,Mpc^{-1}}]$ & $68.77\pm 0.28$ & $69.48\pm 0.51$ & $68.66\pm 0.29$ & $69.48\pm 0.52$ \\
$\Omega_c$ & $0.2490\pm 0.0032$ & $0.228\pm 0.013$ & $0.2539^{+0.0033}_{-0.0067}$ & $0.231\pm 0.014$ \\
$\Omega_c h^2$ & $0.11775\pm 0.00062$ & $0.1098\pm 0.0048$ & $0.11966^{+0.00066}_{-0.0023}$ & $0.1115\pm 0.0056$ \\
$\Omega_c h^2|_{\rm rec}$ & $0.11775\pm 0.00062$ & $0.11872\pm 0.00084$ & $0.11749\pm 0.00066$ & $0.11848\pm 0.00087$ \\
$\omega_b$ & $0.02264\pm 0.00012$ & $0.02256\pm 0.00013$ & $0.02266\pm 0.00012$ & $0.02257\pm 0.00013$ \\
$M_0$ & $-19.3984\pm 0.0084$ & $-19.383\pm 0.013$ & $-19.4010\pm 0.0087$ & $-19.383\pm 0.013$ \\
$r_d\,[{\rm Mpc}]$ & $147.47\pm 0.18$ & $147.32\pm 0.20$ & $147.50\pm 0.18$ & $147.36\pm 0.20$ \\
$\beta$ & -- & $-0.17^{+0.11}_{-0.10}$ & -- & $-0.24^{+0.13}_{-0.11}$ \\
$\tilde{\xi}$ & -- & -- & $< 0.141$ & $< 0.313$ \\
$s$ & -- & -- & $< 0.308$ & $< 0.281$ \\
$3\xi/H_0$ & -- & -- & $< 0.0289$ & $< 0.0634$ \\
$\zeta_0\,[{\rm Pa\,s}]$ & -- & -- & $< 1.15\times 10^{6}$ & $< 2.55\times 10^{6}$ \\
\hline
\end{tabular}
\label{tab:constraints_lcdm}
\end{table*}

\begin{table*}
\centering
\caption{Same as Table~\ref{tab:constraints_lcdm}, for the $w_0w_a$CDM-based models. $^\dagger$Prior-limited: in the interacting CPL models, $\beta$ and $\Omega_c$ are degenerate and their posteriors are truncated by the prior $\Omega_c\in[0.1,0.5]$ (see Sec.~\ref{subsec:res_interaction}); for $\Omega_c$ we quote the one-sided $68\%$ and $95\%$ limits for I$w_0w_a$CDM and IV$w_0w_a$CDM, respectively.}
\begin{tabular}{lcccc}
\hline
Parameter & $w_0w_a$CDM & I$w_0w_a$CDM & V$w_0w_a$CDM & IV$w_0w_a$CDM \\
\hline
$H_0\,[{\rm km\,s^{-1}\,Mpc^{-1}}]$ & $68.97\pm 0.55$ & $68.98\pm 0.55$ & $68.92\pm 0.54$ & $68.92\pm 0.54$ \\
$\Omega_c$ & $0.2522\pm 0.0044$ & $> 0.237$\,$^\dagger$ & $0.2692^{+0.0062}_{-0.020}$ & $> 0.148$\,$^\dagger$ \\
$\Omega_c h^2$ & $0.11992\pm 0.00094$ & $0.149\pm 0.056$ & $0.1278^{+0.0022}_{-0.0084}$ & $0.163^{+0.073}_{-0.031}$ \\
$\Omega_c h^2|_{\rm rec}$ & $0.11992\pm 0.00094$ & $0.11990\pm 0.00093$ & $0.11954\pm 0.00096$ & $0.11957\pm 0.00094$ \\
$\omega_b$ & $0.02246\pm 0.00014$ & $0.02246\pm 0.00014$ & $0.02249\pm 0.00014$ & $0.02249\pm 0.00014$ \\
$M_0$ & $-19.382\pm 0.013$ & $-19.381\pm 0.013$ & $-19.382\pm 0.013$ & $-19.382\pm 0.013$ \\
$r_d\,[{\rm Mpc}]$ & $147.14\pm 0.21$ & $147.14\pm 0.21$ & $147.20\pm 0.21$ & $147.20\pm 0.21$ \\
$w_0$ & $-0.886\pm 0.055$ & $-1.00^{+0.26}_{-0.13}$ & $-0.881\pm 0.058$ & $-1.02^{+0.24}_{-0.16}$ \\
$w_a$ & $-0.61^{+0.24}_{-0.21}$ & $-0.73\pm 0.39$ & $-0.73^{+0.29}_{-0.22}$ & $-0.90\pm 0.39$ \\
$\beta$ & -- & $0.6\pm 1.2$\,$^\dagger$ & -- & $0.76^{+1.6}_{-0.75}$\,$^\dagger$ \\
$\tilde{\xi}$ & -- & -- & $< 0.499$ & $< 0.471$ \\
$s$ & -- & -- & $< 0.271$ & $< 0.275$ \\
$3\xi/H_0$ & -- & -- & $< 0.102$ & $< 0.0962$ \\
$\zeta_0\,[{\rm Pa\,s}]$ & -- & -- & $< 4.06\times 10^{6}$ & $< 3.84\times 10^{6}$ \\
\hline
\end{tabular}
\label{tab:constraints_cpl}
\end{table*}

\subsection{Vanilla models}\label{subsec:res_vanilla}

For $\Lambda$CDM, we find $H_0 = 68.77\pm0.28\,{\rm km\,s^{-1}\,Mpc^{-1}}$, $\Omega_c = 0.2490\pm0.0032$ and $r_d = 147.47\pm0.18\,$Mpc. The absolute magnitude, $M_0 = -19.3984\pm0.0084$, lies well below the value $M_0\simeq-19.25$ preferred by the Cepheid calibration alone \cite{Riess:2021jrx}, i.e.\ $H_0$ is set by the CMB and BAO data, and the SH0ES calibrators are fitted with a lower $M_0$. This is the Hubble tension expressed in terms of $M_0$, and none of the extensions studied here removes it, since $H_0\lesssim69.5\,{\rm km\,s^{-1}\,Mpc^{-1}}$ in all models. Moreover, the CMB distance priors are fitted with $\chi^2_{\rm CMB}=6.90$ for three components at the $\Lambda$CDM best fit. That is, within $\Lambda$CDM the late-time data pull the background away from the one preferred by the CMB, in line with the mild BAO-CMB discrepancy reported by the DESI collaboration in $\Lambda$CDM \cite{DESI:2025zgx}.

\begin{figure*}
\centering
\includegraphics[width=0.5\textwidth]{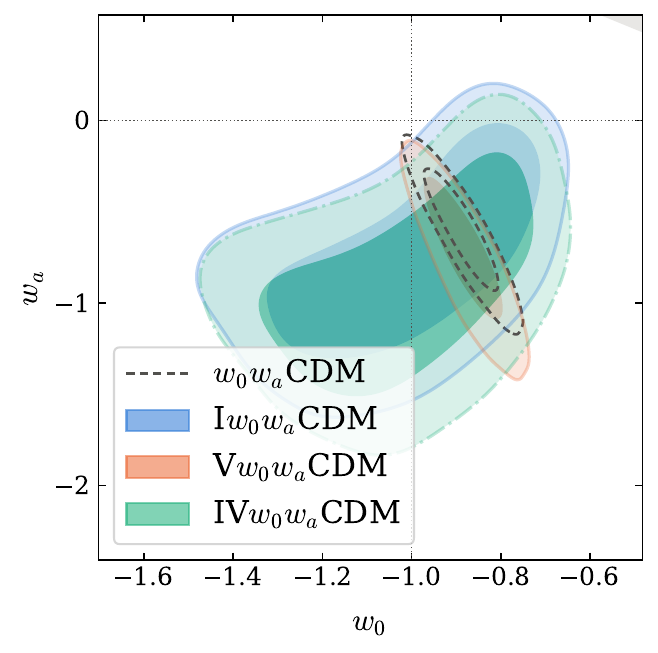}
\caption{$68\%$ and $95\%$ credible regions in the $w_0$-$w_a$ plane for the four $w_0w_a$CDM-based models. The dotted lines mark $w_0=-1$ and $w_a=0$; their intersection is the cosmological constant.}
\label{fig:w0wa}
\end{figure*}

Allowing the DE EoS to evolve removes this tension. For $w_0w_a$CDM, we find
\begin{equation}
w_0 = -0.886\pm0.055~, \qquad w_a = -0.61^{+0.24}_{-0.21}~,
\end{equation}
with $\Delta\chi^2_{\rm min}=-9.66$ relative to $\Lambda$CDM, which corresponds to a $2.65\sigma$ preference for two additional parameters. Notably, $\chi^2_{\rm CMB}$ decreases from $6.90$ to $0.69$, leading to a 64\% improvement from the CMB distance priors. These constraints agree with the reported result from DESI DR2+CMB+Pantheon+, $w_0=-0.838\pm0.055$ and $w_a=-0.62^{+0.22}_{-0.19}$ at $2.8\sigma$ \cite{DESI:2025zgx}; the small shift in $w_0$ is expected due to the additional use of CC and the SH0ES calibrators, and the compressed distance prior rather than the full CMB likelihood. The posterior lies in the $w_0>-1$, $w_a<0$ quadrant (see Fig.~\ref{fig:w0wa}), and the mean values imply a crossing of the phantom divide, $w(z)=-1$, at $z\simeq0.2$. Furthermore, the DM density at recombination, $\Omega_c h^2|_{\rm rec}=0.11992\pm0.00094$, is higher than in $\Lambda$CDM ($0.11775\pm0.00062$), as the CMB-only analysis would prefer.

\subsection{Interacting models and the dark degeneracy}\label{subsec:res_interaction}

\begin{figure*}
\centering
\includegraphics[width=\textwidth]{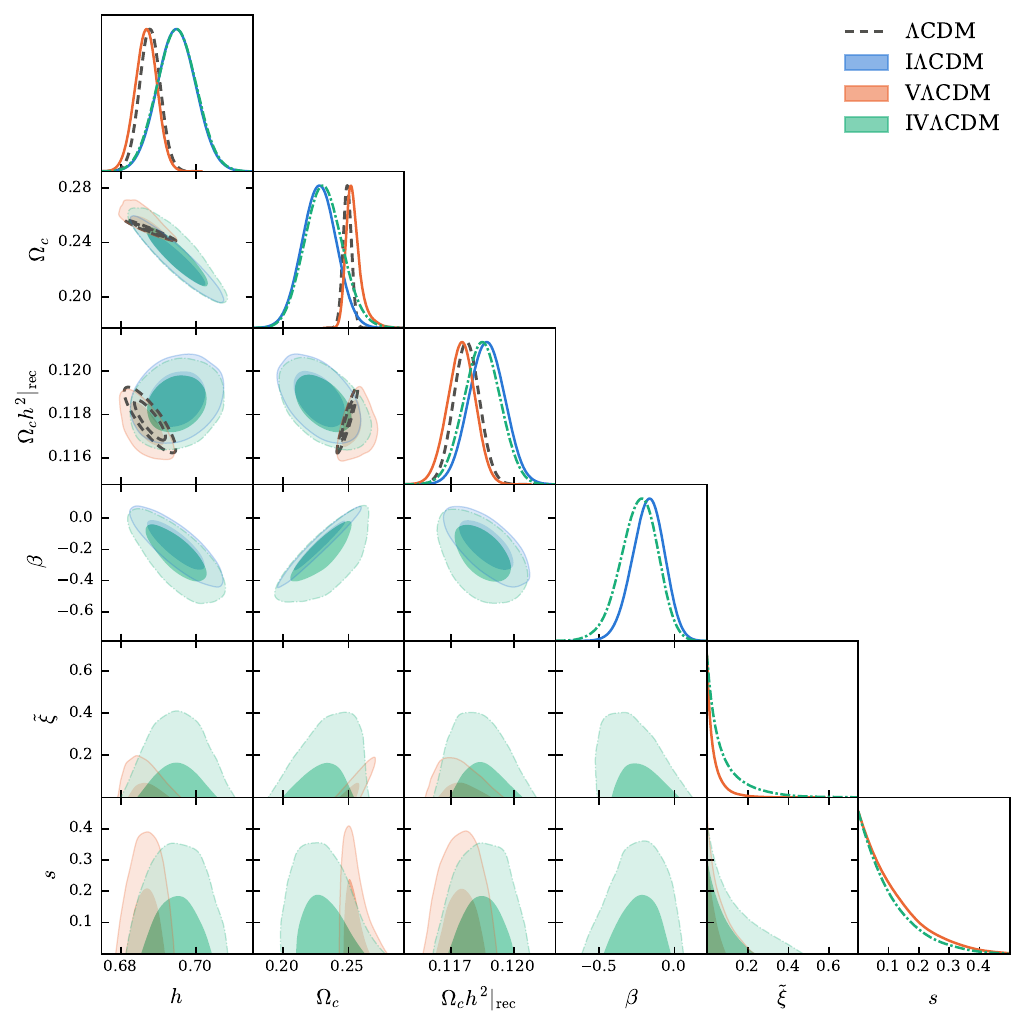}
\caption{One-dimensional marginalized posteriors and $68\%$ and $95\%$ credible regions for the $\Lambda$CDM-based models. The dashed contours show $\Lambda$CDM.}
\label{fig:triangle_lcdm}
\end{figure*}

For I$\Lambda$CDM, the coupling is constrained to $\beta = -0.17^{+0.11}_{-0.10}$, which excludes $\beta=0$ at $68\%$ but not at $95\%$ ($\beta=-0.17^{+0.20}_{-0.21}$), i.e.\ a $\simeq1.6\sigma$ preference for an energy flow from DM to DE. As shown in Fig.~\ref{fig:triangle_lcdm}, $\beta$ is strongly correlated with $\Omega_c$ (correlation coefficient $0.97$) and anti-correlated with $h$ ($-0.83$). For $\beta<0$, $\rho_{dm}$ dilutes faster than $a^{-3}$ once DE becomes relevant, so that for a DM density at recombination fixed by the CMB, the present-day DM density is lower: we find $\Omega_c h^2=0.1098\pm0.0048$ today against $\Omega_c h^2|_{\rm rec}=0.11872\pm0.00084$. The deficit is compensated by a larger $\Omega_{de}=0.726\pm0.014$ and a higher $H_0=69.48\pm0.51\,{\rm km\,s^{-1}\,Mpc^{-1}}$. The interaction improves the fit by $\Delta\chi^2_{\rm min}=-2.68$, while $\chi^2_{\rm CMB}$ decreases by $3.67$; the interaction therefore mainly reconciles the CMB with the late-time data, at the expense of a slightly worse fit to the latter.

The direction of the energy flow agrees with Ref.~\cite{Yang:2025boq}, who found $\varepsilon=-0.0073^{+0.0029}_{-0.0033}$ for $\rho_{dm}\propto(1+z)^{3-\varepsilon}$ from DESI DR1, CMB, CC, SNe and $f\sigma_8$ data, which also corresponds to DM losing energy. In our model, the present-day deviation from the standard dilution law, $d\ln\rho_{dm}/d\ln a + 3 = \beta\,\Omega_{de}/(\Omega_c+\Omega_{de})\simeq-0.13$, is much larger than their constant $\varepsilon$, since the kernel of Eq.~\eqref{eq:Q} vanishes during matter domination, whereas a constant $\varepsilon$ also modifies the DM density before recombination and is therefore tightly constrained by the CMB. The authors in Ref.~\cite{Hernandez-Almada:2020ulm} considered the same kernel with CC alone and found $\beta=0.283^{+0.290}_{-0.197}$; our joint analysis reduces the uncertainty by a factor of $\simeq2$ and prefers the opposite sign.

\begin{figure*}
\centering
\includegraphics[width=\textwidth]{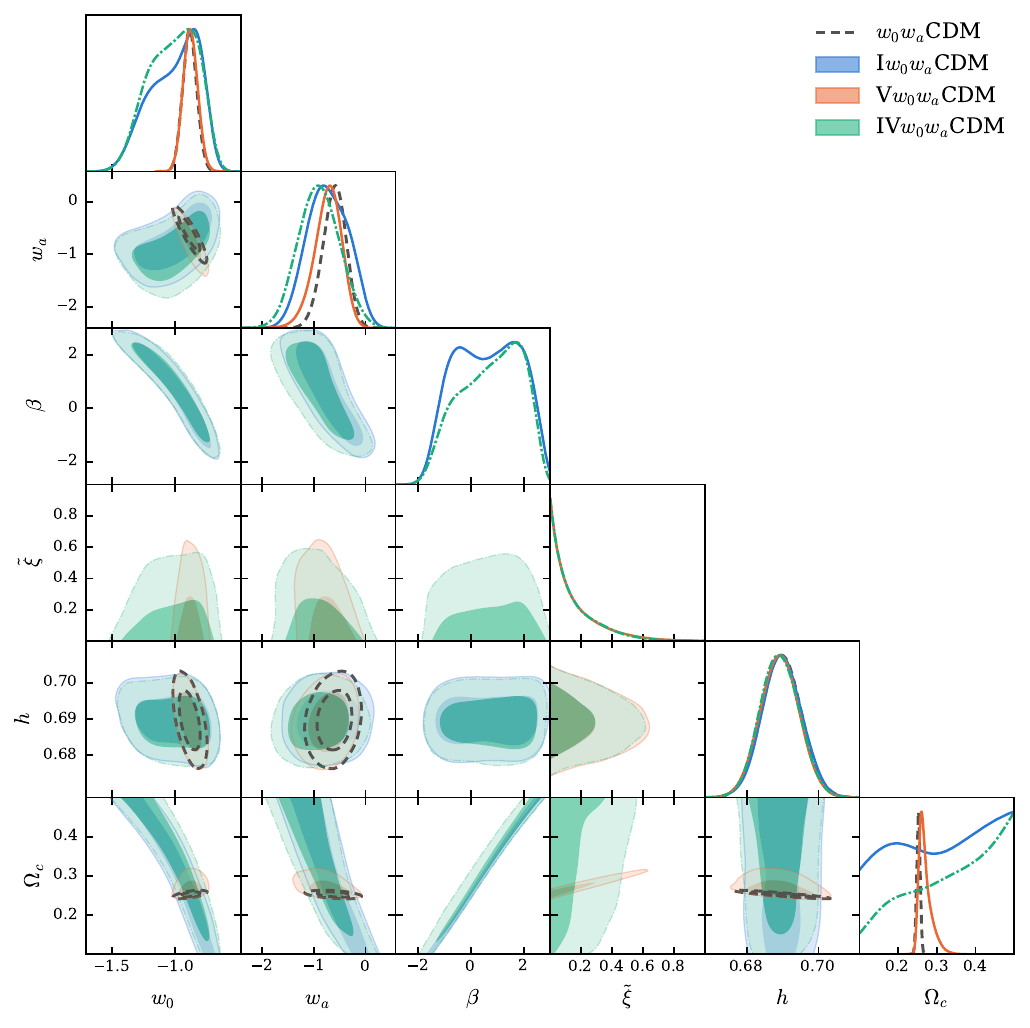}
\caption{Same as figure~\ref{fig:triangle_lcdm}, for the $w_0w_a$CDM-based models. The dashed contours show $w_0w_a$CDM.}
\label{fig:triangle_cpl}
\end{figure*}

\begin{figure*}
\centering
\includegraphics[width=\textwidth]{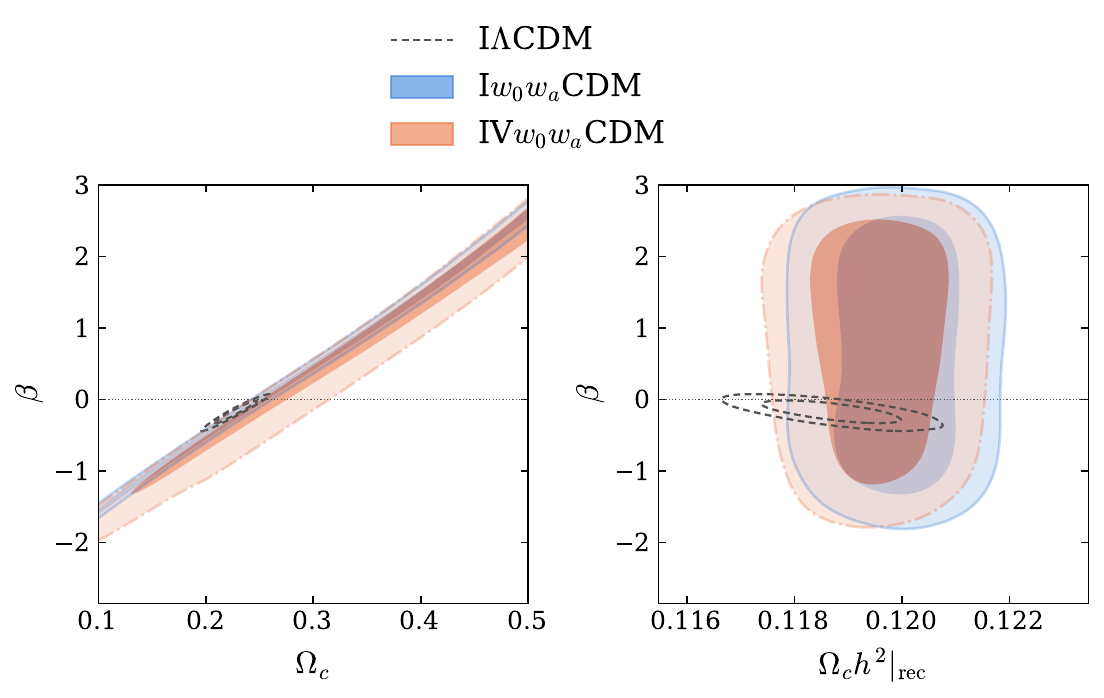}
\caption{$68\%$ and $95\%$ credible regions of the coupling $\beta$ against the present-day DM density parameter $\Omega_c$ (left) and the DM density at recombination $\Omega_c h^2|_{\rm rec}$ (right), for I$\Lambda$CDM, I$w_0w_a$CDM and IV$w_0w_a$CDM. The dotted line marks $\beta=0$.}
\label{fig:beta_degeneracy}
\end{figure*}

The situation is qualitatively different for the CPL models. For I$w_0w_a$CDM, $\beta=0.6\pm1.2$ and its posterior is nearly flat over the range allowed by the prior (see Fig.~\ref{fig:triangle_cpl}). The coupling is almost perfectly correlated with $\Omega_c$ (correlation coefficient $0.998$) and anti-correlated with $w_0$ ($-0.94$) and $w_a$ ($-0.79$), while $H_0$, $r_d$ and $\Omega_c h^2|_{\rm rec}=0.11990\pm0.00093$ are identical to those of $w_0w_a$CDM. The best fit improves only by $\Delta\chi^2=-0.11$ relative to $w_0w_a$CDM, and the best-fit points of I$w_0w_a$CDM ($\beta=2.64$, $\Omega_c=0.50$) and IV$w_0w_a$CDM ($\beta=-1.60$, $\Omega_c=0.10$) sit at opposite edges of the $\Omega_c$ prior with nearly the same likelihood. In Fig.~\ref{fig:beta_degeneracy}, we present the origin of this behaviour. In the $\beta$-$\Omega_c$ plane, the I$w_0w_a$CDM posterior is a narrow band that spans the full prior range of $\Omega_c$, whereas in the $\beta$--$\Omega_c h^2|_{\rm rec}$ plane $\beta$ is uncorrelated with the DM density at recombination. That is, for any value of $\beta$, the CPL parameters and the present-day DM density can be adjusted such that the total dark-sector density, and hence $H(z)$, is unchanged over the redshift range probed by the data. This is the dark degeneracy of the background cosmology \cite{Kunz:2007rk}, which states that background observables constrain only the total energy-momentum tensor of the dark sector, and its split into DM and DE is not unique. For $w=-1$, the DE density can evolve only through the interaction, which breaks the degeneracy, while the two additional degrees of freedom of the CPL parametrisation are sufficient to absorb it. Consequently, the range of $\beta$ in the interacting CPL models is set by the prior on $\Omega_c$, and we do not quote a constraint on $\beta$ for these models. The degeneracy also broadens the CPL constraints to $w_0=-1.00^{+0.26}_{-0.13}$ and $w_a=-0.73\pm0.39$ (see Fig.~\ref{fig:w0wa}). Breaking this degeneracy requires information beyond background expansion, such as the growth of structure ($f\sigma_8$) or CMB lensing, which are sensitive to the DM density itself rather than to the total dark-sector density.

\subsection{Viscous models}\label{subsec:res_viscous}

In all viscous models, the posterior of $\tilde{\xi}$ peaks at $\tilde{\xi}=0$, the best fit lies at $\tilde{\xi}\to0$, and the maximum likelihood is that of the corresponding non-viscous model. Hence, the data show weak evidence for bulk viscosity in the DM sector, and we quote $95\%$ upper limits. For V$\Lambda$CDM, we obtain the following
\begin{eqnarray} 
\tilde{\xi} &< 0.141~,\qquad 3\xi/H_0 < 0.029~,\\ \nonumber \zeta_0 &< 1.15\times10^{6}\,{\rm Pa\,s}~, \quad s<0.308~,
\end{eqnarray}
while for V$w_0w_a$CDM, the bound relaxes to $\tilde{\xi}<0.499$, i.e.\ $\zeta_0<4.06\times10^{6}\,$Pa\,s. The constraint on $\tilde{\xi}$ arises from a degeneracy with the present-day DM density, as shown in Figs.~\ref{fig:triangle_lcdm} and \ref{fig:triangle_cpl}. Since $\zeta>0$ slows down the dilution of DM, the comoving DM density $a^3\rho_{\rm dm}$ increases after recombination, so that a given $\Omega_c h^2|_{\rm rec}$, fixed by the CMB, corresponds to a larger $\Omega_c h^2$ today. Indeed, $\tilde{\xi}$ is correlated with the present-day $\Omega_c h^2$ (correlation coefficient $0.96$ in V$\Lambda$CDM and $0.99$ in V$w_0w_a$CDM), whose posterior acquires a tail towards larger values, whereas $\Omega_c h^2|_{\rm rec}$ is unaffected. The degeneracy is limited by the late-time data, which constrain the present-day matter density. In the V$w_0w_a$CDM model, the additional freedom of the CPL parametrization partly absorbs the modified expansion history, weakening the bound on $\tilde{\xi}$ by a factor of $\simeq3.5$. Furthermore, we find that the exponent $s$ is anti-correlated with $\tilde{\xi}$ (correlation coefficient $\simeq-0.4$ in all viscous models). A larger $s$ extends the viscous effects to higher redshifts, since the ratio of the viscous source to the Hubble dilution term scales as $a^{3(1/2-s)}$ during matter domination, which the data and the criterion of Eq.~\eqref{eq:criterion} restrict for a sizable viscosity.

When both effects are present, $\beta$ and $\tilde{\xi}$ act in opposite directions on $\rho_{dm}$, since $\beta<0$ accelerates the dilution of DM whereas $\zeta>0$ slows it down. Therefore, in the IV$\Lambda$CDM case, this leads to an anti-correlation between $\beta$ and $\tilde{\xi}$ (correlation coefficient $-0.42$), thereby shifting the bounds on $\beta=-0.24^{+0.13}_{-0.11}$ and $\tilde{\xi}<0.313$ ($\zeta_0<2.55\times10^{6}\,$Pa\,s). A similar anti-correlation between the viscosity and the coupling was reported in Ref.~\cite{Hernandez-Almada:2020ulm}. On the other hand, in the IV$w_0w_a$CDM case, the direction of $\Omega_c$ driven by the dark degeneracy, the correlation of $\tilde{\xi}$ with $\Omega_c$ drops to $0.05$, and we find $\tilde{\xi}<0.471$ ($\zeta_0<3.84\times10^{6}\,$Pa\,s).

Our bounds on the present-day bulk viscosity, $\zeta_0\lesssim(1$--$4)\times10^{6}\,$Pa\,s, are a factor of $\simeq2.5$--$9$ stronger than the background bound $\zeta\lesssim10^{7}\,$Pa\,s reported in Ref.~\cite{Velten:2012uv}, which is due to the precision of the DESI DR2 and Pantheon+ data and to the CMB distance priors, which fix the DM density at recombination. On the other hand, authors in Ref.~\cite{Hernandez-Almada:2020ulm} found a mild preference for a non-zero viscosity by analyzing CC alone, which is not supported by the joint data set used here. Nevertheless, our bounds remain weaker than the bounds presented in Ref. \cite{Velten:2012uv} driven by the formation of dwarf galaxies, $\zeta\lesssim10^{-3}\,$Pa\,s, which relies on the growth of viscous DM perturbations.

\begin{table*}
\centering
\caption{Model comparison relative to $\Lambda$CDM. $k$ is the number of free parameters, $\Delta\chi^2_{\rm min}=-2\Delta\ln\mathcal{L}_{\rm max}$, and $\chi^2_{\rm CMB}$ is the contribution of the three CMB distance-prior components at the best fit. Negative $\Delta\chi^2_{\rm min}$, $\Delta{\rm AIC}$ and $\Delta{\rm BIC}$, and positive $\ln\mathcal{B}$, favour the extended model.}
\begin{tabular}{lccccccc}
\hline
Model & $k$ & $\Delta\chi^2_{\rm min}$ & $\chi^2_{\rm CMB}$ & $\Delta{\rm AIC}$ & $\Delta{\rm BIC}$ & $\ln\mathcal{Z}$ & $\ln\mathcal{B}_{i,\Lambda{\rm CDM}}$ \\
\hline
$\Lambda$CDM & 4 & $0$ & $6.90$ & $0$ & $0$ & $753.31\pm0.16$ & -- \\
I$\Lambda$CDM & 5 & $-2.68$ & $3.23$ & $-0.68$ & $+4.76$ & $751.85\pm0.20$ & $-1.46\pm0.25$ \\
V$\Lambda$CDM & 6 & $0$ & $6.90$ & $+4.00$ & $+14.88$ & $749.94\pm0.19$ & $-3.37\pm0.25$ \\
IV$\Lambda$CDM & 7 & $-2.68$ & $3.23$ & $+3.32$ & $+19.64$ & $748.81\pm0.20$ & $-4.50\pm0.26$ \\
\hline
$w_0w_a$CDM & 6 & $-9.66$ & $0.69$ & $-5.66$ & $+5.22$ & $751.92\pm0.18$ & $-1.39\pm0.24$ \\
I$w_0w_a$CDM & 7 & $-9.77$ & $0.67$ & $-3.77$ & $+12.55$ & $751.63\pm0.21$ & $-1.68\pm0.26$ \\
V$w_0w_a$CDM & 8 & $-9.66$ & $0.69$ & $-1.66$ & $+20.11$ & $749.77\pm0.20$ & $-3.54\pm0.26$ \\
IV$w_0w_a$CDM & 9 & $-9.90$ & $0.62$ & $+0.10$ & $+27.30$ & $749.45\pm0.21$ & $-3.86\pm0.26$ \\
\hline
\end{tabular}
\label{tab:comparison}
\end{table*}


\subsection{Model comparison}\label{subsec:res_comparison}

In Table~\ref{tab:comparison}, we summarise the statistical comparison of all models with $\Lambda$CDM. According to the Bayesian evidence, $\Lambda$CDM is the preferred model, and none of the extensions is favoured. The pure interacting and the vanilla CPL models are weakly disfavoured, with $\ln\mathcal{B}_{i,\Lambda{\rm CDM}}$ between $-1.39$ and $-1.68$, whereas all viscous models are moderately disfavoured, with $\ln\mathcal{B}_{i,\Lambda{\rm CDM}}$ between $-3.37$ and $-4.50$. The penalty on the viscous models arises entirely from the prior volume: they reach the same $\chi^2_{\rm min}$ as their non-viscous counterparts, so that adding $(\tilde{\xi},s)$ costs $\Delta\ln\mathcal{Z}\simeq-2.2$ to $-3.4$ without any improvement of the fit. Similarly, relative to their non-viscous counterparts, the viscous models have $\Delta{\rm AIC}\simeq+4$, i.e., exactly the penalty $2\Delta k$ for the two additional parameters $(\tilde\xi, s)$, since $\Delta\chi^2_{\rm min}=0$.

The AIC instead prefers $w_0w_a$CDM ($\Delta{\rm AIC}=-5.66$) and, to a lesser extent, I$w_0w_a$CDM ($\Delta{\rm AIC}=-3.77$), while the BIC disfavours all extensions, given its stronger penalty $(k\ln N)$, for $N=1704$ data points. The difference between the AIC and the evidence for $w_0w_a$CDM reflects the prior volume of $(w_0,w_a)$; the improvement $\Delta\chi^2_{\rm min}=-9.66$ is not large enough to compensate for the wide priors listed in Table~\ref{tab:priors}. We note that the evidence of the interacting CPL models also depends on the prior range of $\Omega_c$, due to the dark degeneracy--- as discussed in Sec.~\ref{subsec:res_interaction}.

\begin{figure}
\centering
\includegraphics[width=0.45\textwidth]{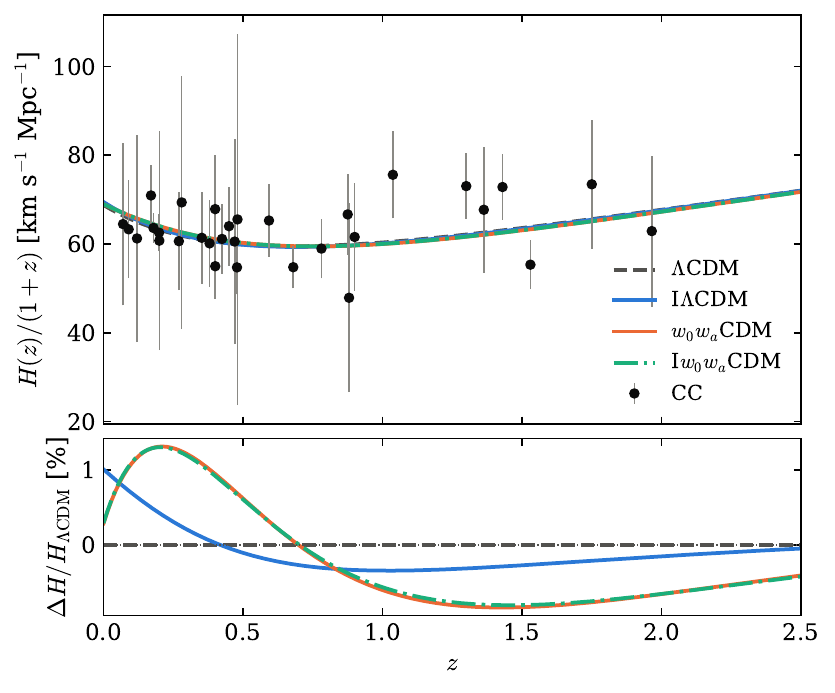}
\caption{Top: best-fit expansion histories $H(z)/(1+z)$ together with the cosmic-chronometer measurements. Bottom: relative difference with respect to the $\Lambda$CDM best fit. The viscous models are not shown, since their best fits coincide with those of the corresponding non-viscous models.}
\label{fig:Hz}
\end{figure}

In Fig.~\ref{fig:Hz}, we compare the best-fit expansion histories. All models agree with $\Lambda$CDM to within $\simeq1.3\%$ for $0<z<2.5$. The $w_0w_a$CDM and I$w_0w_a$CDM curves are indistinguishable, even though the latter has $\beta=2.64$ and $\Omega_c=0.50$, illustrating the dark degeneracy at the level of $H(z)$. For I$\Lambda$CDM, the expansion rate is $\simeq1\%$ higher than in $\Lambda$CDM today and slightly lower at $z\gtrsim0.4$, reflecting a higher $H_0$ and lower present-day DM density.

\section{Conclusion}\label{sec:conclusion}

In this work, we have constrained a coupled dark sector in which DM carries bulk viscosity and exchanges energy with DE through the non-linear kernel $Q=\beta H\rho_{dm}\rho_{de}/(\rho_{dm}+\rho_{de})$, with dark energy described either by the cosmological constant or by the CPL parametrization. We have analysed the eight models obtained by activating and deactivating the interaction and the viscosity (Table~\ref{tab:models}), using cosmic chronometers, DESI DR2 BAO, Pantheon+ SNe~Ia calibrated with the SH0ES Cepheid hosts, and the Planck 2018 distance priors, and we have computed the Bayesian evidence of each model with \texttt{PolyChord}. For the interacting models without viscosity, we evaluated closed-form solutions for $\rho_{dm}$ and $\rho_{de}$ by introducing a ratio $r=\rho_{dm}/\rho_{de}$ for $w=-1$ and the CPL case. For the viscous dark matter case, the evolution equation reduces to a linear equation after the substitution $u=\rho_{dm}^{1-s}$. Since the compressed CMB likelihood and the fitting formula for $r_d$ are calibrated on standard pre-recombination physics, we evaluated all early-Universe quantities with the DM density at recombination and rejected parameter points for which the comoving DM density varies by more than $1\%$ between $z=10^4$ and recombination. Our main results can be summarised as follows:
\begin{itemize}
    \item The data prefer dynamical dark energy. For $w_0w_a$CDM, we find $w_0=-0.886\pm0.055$ and $w_a=-0.61^{+0.24}_{-0.21}$, with $\Delta\chi^2_{\rm min}=-9.66$ relative to $\Lambda$CDM, i.e.\ a $2.65\sigma$ preference, in agreement with the DESI DR2 results. About $\sim64\%$ of this improvement comes from the CMB distance priors, which are in mild tension with the late-time data within $\Lambda$CDM ($\chi^2_{\rm CMB}=6.90$) and are fitted well once dynamical evolution of DE was allowed ($\chi^2_{\rm CMB}=0.69$).
    
    \item For the cosmological constant $\Lambda$ case, the interaction is constrained to $\beta=-0.17^{+0.11}_{-0.10}$, and a $\simeq1.6\sigma$ preference for an energy flow from DM to DE. The interaction lowers the present-day dark matter density while keeping its value at recombination fixed, and raises the Hubble constant to $H_0=69.48\pm0.51\,{\rm km\,s^{-1}\,Mpc^{-1}}$, which is not sufficient to alleviate the Hubble tension.
    
    \item When dark energy follows the CPL parametrisation, background data do not constrain the coupling. The coupling $\beta$ is almost degenerate with the present-day DM density and with $(w_0,w_a)$, and the best-fit expansion histories of $w_0w_a$CDM and I$w_0w_a$CDM are indistinguishable. This can be interpreted as a dark degeneracy, where background observables constrain only the total dark-sector density, and the CPL parametrisation has enough freedom to absorb the energy exchange.
    
    \item The data show weak evidence for bulk viscosity in the dark matter sector. We obtain $95\%$ upper limits $\tilde{\xi}<0.141$, i.e.\ $\zeta_0<1.15\times10^{6}\,$Pa\,s, for V$\Lambda$CDM and $\zeta_0<4.06\times10^{6}\,$Pa\,s for V$w_0w_a$CDM, together with $s\lesssim0.3$. These bounds are stronger than previously reported constraints from background observables \cite{Velten:2012uv}, and are set by the degeneracy between viscosity and present-day DM density, given the DM density at recombination fixed by the CMB.
    
    \item According to the Bayesian evidence, $\Lambda$CDM remains the preferred model. The pure interacting and the vanilla CPL models are weakly disfavoured ($-1.68\leq\ln\mathcal{B}_{i,\Lambda{\rm CDM}}\leq-1.39$), and all viscous models are moderately disfavoured ($-4.50\leq\ln\mathcal{B}_{i,\Lambda{\rm CDM}}\leq-3.37$), since the viscosity does not improve the fit relative to the non-viscous counterparts. The AIC, which does not penalize the prior volume, instead prefers $w_0w_a$CDM ($\Delta{\rm AIC}=-5.66$).
\end{itemize}

Our analysis is restricted to the background cosmology, and therefore has some limitations. The CMB information enters through compressed distance priors, which are valid only as long as the pre-recombination physics is standard, a condition we have enforced explicitly [see Eq. \eqref{eq:criterion}]. Moreover, the background data alone cannot break the dark degeneracy found in the interacting CPL models. However, observations sensitive to the DM density itself, such as redshift-space distortions ($f\sigma_8$) and CMB lensing, may break this degeneracy and would also probe the effect of the viscosity on the growth of DM perturbations, which may provide much stronger constraints on $\zeta$ than the background expansion. We will include the linear perturbations of the coupled and viscous dark sector, together with the full CMB likelihood in the future work.



\section*{Data availability}
The data underlying this article and the code used to compute the bounds will be shared on reasonable request to the corresponding author.

\bibliography{biblio}

@article{Jimenez:2001gg,
    author = "Jimenez, Raul and Loeb, Abraham",
    title = "{Constraining cosmological parameters based on relative galaxy ages}",
    eprint = "astro-ph/0106145",
    archivePrefix = "arXiv",
    doi = "10.1086/340549",
    journal = "Astrophys. J.",
    volume = "573",
    pages = "37--42",
    year = "2002"
}

@article{Moresco:2022phi,
    author = "Moresco, Michele and others",
    title = "{Unveiling the Universe with emerging cosmological probes}",
    eprint = "2201.07241",
    archivePrefix = "arXiv",
    primaryClass = "astro-ph.CO",
    doi = "10.1007/s41114-022-00040-z",
    journal = "Living Rev. Rel.",
    volume = "25",
    number = "1",
    pages = "6",
    year = "2022"
}

@article{Stern:2009ep,
    author = "Stern, Daniel and Jimenez, Raul and Verde, Licia and Kamionkowski, Marc and Stanford, S. Adam",
    title = "{Cosmic Chronometers: Constraining the Equation of State of Dark Energy. I: H(z) Measurements}",
    eprint = "0907.3149",
    archivePrefix = "arXiv",
    primaryClass = "astro-ph.CO",
    doi = "10.1088/1475-7516/2010/02/008",
    journal = "JCAP",
    volume = "02",
    pages = "008",
    year = "2010"
}

@article{Moresco:2012jh,
    author = "Moresco, M. and others",
    title = "{Improved constraints on the expansion rate of the Universe up to z{\textasciitilde}1.1 from the spectroscopic evolution of cosmic chronometers}",
    eprint = "1201.3609",
    archivePrefix = "arXiv",
    primaryClass = "astro-ph.CO",
    doi = "10.1088/1475-7516/2012/08/006",
    journal = "JCAP",
    volume = "08",
    pages = "006",
    year = "2012"
}

@article{Moresco:2016mzx,
    author = "Moresco, Michele and Pozzetti, Lucia and Cimatti, Andrea and Jimenez, Raul and Maraston, Claudia and Verde, Licia and Thomas, Daniel and Citro, Annalisa and Tojeiro, Rita and Wilkinson, David",
    title = "{A 6{\%} measurement of the Hubble parameter at $z\sim0.45$: direct evidence of the epoch of cosmic re-acceleration}",
    eprint = "1601.01701",
    archivePrefix = "arXiv",
    primaryClass = "astro-ph.CO",
    doi = "10.1088/1475-7516/2016/05/014",
    journal = "JCAP",
    volume = "05",
    pages = "014",
    year = "2016"
}

@article{Moresco:2015cya,
    author = "Moresco, Michele",
    title = "{Raising the bar: new constraints on the Hubble parameter with cosmic chronometers at z {\ensuremath{\sim}} 2}",
    eprint = "1503.01116",
    archivePrefix = "arXiv",
    primaryClass = "astro-ph.CO",
    doi = "10.1093/mnrasl/slv037",
    journal = "Mon. Not. Roy. Astron. Soc.",
    volume = "450",
    number = "1",
    pages = "L16--L20",
    year = "2015"
}

@article{Ratsimbazafy:2017vga,
    author = {Ratsimbazafy, A. L. and Loubser, S. I. and Crawford, S. M. and Cress, C. M. and Bassett, B. A. and Nichol, R. C. and V{\"a}is{\"a}nen, P.},
    title = "{Age-dating Luminous Red Galaxies observed with the Southern African Large Telescope}",
    eprint = "1702.00418",
    archivePrefix = "arXiv",
    primaryClass = "astro-ph.CO",
    doi = "10.1093/mnras/stx301",
    journal = "Mon. Not. Roy. Astron. Soc.",
    volume = "467",
    number = "3",
    pages = "3239--3254",
    year = "2017"
}

@article{Zhang:2012mp,
    author = "Zhang, Cong and Zhang, Han and Yuan, Shuo and Zhang, Tong-Jie and Sun, Yan-Chun",
    title = "{Four new observational $H(z)$ data from luminous red galaxies in the Sloan Digital Sky Survey data release seven}",
    eprint = "1207.4541",
    archivePrefix = "arXiv",
    primaryClass = "astro-ph.CO",
    doi = "10.1088/1674-4527/14/10/002",
    journal = "Res. Astron. Astrophys.",
    volume = "14",
    number = "10",
    pages = "1221--1233",
    year = "2014"
}

@article{DESI:2024mwx,
    author = "Adame, A. G. and others",
    collaboration = "DESI",
    title = "{DESI 2024 VI: cosmological constraints from the measurements of baryon acoustic oscillations}",
    eprint = "2404.03002",
    archivePrefix = "arXiv",
    primaryClass = "astro-ph.CO",
    reportNumber = "FERMILAB-PUB-24-0154-PPD",
    doi = "10.1088/1475-7516/2025/02/021",
    journal = "JCAP",
    volume = "02",
    pages = "021",
    year = "2025"
}

@article{Planck:2018vyg,
    author = "Aghanim, N. and others",
    collaboration = "Planck",
    title = "{Planck 2018 results. VI. Cosmological parameters}",
    eprint = "1807.06209",
    archivePrefix = "arXiv",
    primaryClass = "astro-ph.CO",
    doi = "10.1051/0004-6361/201833910",
    journal = "Astron. Astrophys.",
    volume = "641",
    pages = "A6",
    year = "2020",
    note = "[Erratum: Astron.Astrophys. 652, C4 (2021)]"
}

@article{Hu:1995en,
    author = "Hu, Wayne and Sugiyama, Naoshi",
    title = "{Small scale cosmological perturbations: An Analytic approach}",
    eprint = "astro-ph/9510117",
    archivePrefix = "arXiv",
    reportNumber = "IASSNS-AST-95-42, CFPA-TH-95-18, UTAP-212",
    doi = "10.1086/177989",
    journal = "Astrophys. J.",
    volume = "471",
    pages = "542--570",
    year = "1996"
}

@article{Zhai:2018vmm,
    author = "Zhai, Zhongxu and Wang, Yun",
    title = "{Robust and model-independent cosmological constraints from distance measurements}",
    eprint = "1811.07425",
    archivePrefix = "arXiv",
    primaryClass = "astro-ph.CO",
    doi = "10.1088/1475-7516/2019/07/005",
    journal = "JCAP",
    volume = "07",
    pages = "005",
    year = "2019"
}

@article{DESI:2025zgx,
    author = "Abdul Karim, M. and others",
    collaboration = "DESI",
    title = "{DESI DR2 results. II. Measurements of baryon acoustic oscillations and cosmological constraints}",
    eprint = "2503.14738",
    archivePrefix = "arXiv",
    primaryClass = "astro-ph.CO",
    reportNumber = "FERMILAB-PUB-25-0169-PPD",
    doi = "10.1103/tr6y-kpc6",
    journal = "Phys. Rev. D",
    volume = "112",
    number = "8",
    pages = "083515",
    year = "2025"
}

@article{Chen:2018dbv,
    author = "Chen, Lu and Huang, Qing-Guo and Wang, Ke",
    title = "{Distance Priors from Planck Final Release}",
    eprint = "1808.05724",
    archivePrefix = "arXiv",
    primaryClass = "astro-ph.CO",
    doi = "10.1088/1475-7516/2019/02/028",
    journal = "JCAP",
    volume = "02",
    pages = "028",
    year = "2019"
}

@article{Scolnic:2021amr,
    author = "Scolnic, Dan and others",
    title = "{The Pantheon+ Analysis: The Full Data Set and Light-curve Release}",
    eprint = "2112.03863",
    archivePrefix = "arXiv",
    primaryClass = "astro-ph.CO",
    doi = "10.3847/1538-4357/ac8b7a",
    journal = "Astrophys. J.",
    volume = "938",
    number = "2",
    pages = "113",
    year = "2022"
}

@article{Riess:2021jrx,
    author = "Riess, Adam G. and others",
    title = "{A Comprehensive Measurement of the Local Value of the Hubble Constant with 1 km s$^{-1}$ Mpc$^{-1}$ Uncertainty from the Hubble Space Telescope and the SH0ES Team}",
    eprint = "2112.04510",
    archivePrefix = "arXiv",
    primaryClass = "astro-ph.CO",
    doi = "10.3847/2041-8213/ac5c5b",
    journal = "Astrophys. J. Lett.",
    volume = "934",
    number = "1",
    pages = "L7",
    year = "2022"
}

@article{Handley:2015fda,
    author = "Handley, W. J. and Hobson, M. P. and Lasenby, A. N.",
    title = "{PolyChord: nested sampling for cosmology}",
    eprint = "1502.01856",
    archivePrefix = "arXiv",
    primaryClass = "astro-ph.CO",
    doi = "10.1093/mnrasl/slv047",
    journal = "Mon. Not. Roy. Astron. Soc.",
    volume = "450",
    number = "1",
    pages = "L61--L65",
    year = "2015"
}

@article{Eckart:1940te,
    author = "Eckart, Carl",
    title = "{The Thermodynamics of irreversible processes. 3.. Relativistic theory of the simple fluid}",
    doi = "10.1103/PhysRev.58.919",
    journal = "Phys. Rev.",
    volume = "58",
    pages = "919--924",
    year = "1940"
}

@article{Chevallier:2000qy,
    author = "Chevallier, Michel and Polarski, David",
    title = "{Accelerating universes with scaling dark matter}",
    eprint = "gr-qc/0009008",
    archivePrefix = "arXiv",
    doi = "10.1142/S0218271801000822",
    journal = "Int. J. Mod. Phys. D",
    volume = "10",
    pages = "213--224",
    year = "2001"
}

@article{Linder:2002et,
    author = "Linder, Eric V.",
    title = "{Exploring the expansion history of the universe}",
    eprint = "astro-ph/0208512",
    archivePrefix = "arXiv",
    doi = "10.1103/PhysRevLett.90.091301",
    journal = "Phys. Rev. Lett.",
    volume = "90",
    pages = "091301",
    year = "2003"
}

@article{Li:2013bya,
    author = "Li, Yun-He and Zhang, Xin",
    title = "{Large-scale stable interacting dark energy model: Cosmological perturbations and observational constraints}",
    eprint = "1312.6328",
    archivePrefix = "arXiv",
    primaryClass = "astro-ph.CO",
    doi = "10.1103/PhysRevD.89.083009",
    journal = "Phys. Rev. D",
    volume = "89",
    number = "8",
    pages = "083009",
    year = "2014"
}

@article{Arevalo:2011hh,
    author = "Ar\'evalo, Fabiola and Bacalhau, Anna Paula Ramos and Zimdahl, Winfried",
    title = "{Cosmological dynamics with non-linear interactions}",
    eprint = "1112.5095",
    archivePrefix = "arXiv",
    primaryClass = "astro-ph.CO",
    doi = "10.1088/0264-9381/29/23/235001",
    journal = "Class. Quant. Grav.",
    volume = "29",
    pages = "235001",
    year = "2012"
}

@article{vanderWesthuizen:2025nld,
    author = "van der Westhuizen, Marcel and Abebe, Amare and Di Valentino, Eleonora",
    title = "{II. Non-linear interacting dark energy: Analytical solutions and theoretical pathologies}",
    eprint = "2509.04494",
    archivePrefix = "arXiv",
    primaryClass = "gr-qc",
    doi = "10.1016/j.dark.2025.102120",
    journal = "Phys. Dark Univ.",
    volume = "50",
    pages = "102120",
    year = "2025"
}

@article{Figueruelo:2026abc,
    author = "Figueruelo, David and van der Westhuizen, Marcel and Abebe, Amare and Di Valentino, Eleonora",
    title = "{Late-time background constraints on linear and non-linear interacting dark energy after DESI DR2}",
    eprint = "2601.03122",
    archivePrefix = "arXiv",
    primaryClass = "astro-ph.CO",
    journal = "Phys. Dark Univ.",
    volume = "52",
    pages = "102238",
    year = "2026"
}

@article{Chander:2026abc,
    author = "Chander, Lokesh and Singh, C. P.",
    title = "{Cosmological constraints on the interacting viscous dark matter and decaying vacuum energy models}",
    eprint = "2609.10573",
    archivePrefix = "arXiv",
    primaryClass = "physics.gen-ph",
    month = "9",
    year = "2026"
}

@article{Valiviita:2008iv,
    author = "Valiviita, Jussi and Majerotto, Elisabetta and Maartens, Roy",
    title = "{Instability in interacting dark energy and dark matter fluids}",
    eprint = "0804.0232",
    archivePrefix = "arXiv",
    primaryClass = "astro-ph",
    doi = "10.1088/1475-7516/2008/07/020",
    journal = "JCAP",
    volume = "07",
    pages = "020",
    year = "2008"
}

@article{Gavela:2009cy,
    author = "Gavela, M. B. and Hernandez, D. and Lopez Honorez, L. and Mena, O. and Rigolin, S.",
    title = "{Dark coupling}",
    eprint = "0901.1611",
    archivePrefix = "arXiv",
    primaryClass = "astro-ph.CO",
    doi = "10.1088/1475-7516/2009/07/034",
    journal = "JCAP",
    volume = "07",
    pages = "034",
    year = "2009",
    note = "[Erratum: JCAP 05, E01 (2010)]"
}

@article{Velten:2011bg,
    author = "Velten, Hermano and Schwarz, Dominik J.",
    title = "{Constraints on dissipative unified dark matter}",
    eprint = "1107.1143",
    archivePrefix = "arXiv",
    primaryClass = "astro-ph.CO",
    doi = "10.1088/1475-7516/2011/09/016",
    journal = "JCAP",
    volume = "09",
    pages = "016",
    year = "2011"
}

@article{Velten:2012uv,
    author = "Velten, Hermano and Schwarz, Dominik J.",
    title = "{Dissipation of dark matter}",
    eprint = "1206.0986",
    archivePrefix = "arXiv",
    primaryClass = "astro-ph.CO",
    doi = "10.1103/PhysRevD.86.083501",
    journal = "Phys. Rev. D",
    volume = "86",
    pages = "083501",
    year = "2012"
}

@article{Velten:2013qna,
    author = "Velten, H. and Schwarz, D. J. and Fabris, J. C. and Zimdahl, W.",
    title = "{Viscous dark matter growth in (neo-)Newtonian cosmology}",
    eprint = "1307.6536",
    archivePrefix = "arXiv",
    primaryClass = "astro-ph.CO",
    doi = "10.1103/PhysRevD.88.103522",
    journal = "Phys. Rev. D",
    volume = "88",
    pages = "103522",
    year = "2013"
}

@article{Bhatt:2019qbq,
    author = "Bhatt, Jitesh R. and Mishra, Arvind Kumar and Nayak, Alekha C.",
    title = "{Viscous dark matter and 21 cm cosmology}",
    eprint = "1901.08451",
    archivePrefix = "arXiv",
    primaryClass = "astro-ph.CO",
    doi = "10.1103/PhysRevD.100.063539",
    journal = "Phys. Rev. D",
    volume = "100",
    number = "6",
    pages = "063539",
    year = "2019"
}

@article{Li:2009mf,
    author = "Li, Baojiu and Barrow, John D.",
    title = "{Does Bulk Viscosity Create a Viable Unified Dark Matter Model?}",
    eprint = "0902.3163",
    archivePrefix = "arXiv",
    primaryClass = "gr-qc",
    doi = "10.1103/PhysRevD.79.103521",
    journal = "Phys. Rev. D",
    volume = "79",
    pages = "103521",
    year = "2009"
}

@article{Brevik:2017msy,
    author = "Brevik, Iver and Gr{\o}n, {\O}yvind and de Haro, Jaume and Odintsov, Sergei D. and Saridakis, Emmanuel N.",
    title = "{Viscous Cosmology for Early- and Late-Time Universe}",
    eprint = "1706.02543",
    archivePrefix = "arXiv",
    primaryClass = "gr-qc",
    doi = "10.1142/S0218271817300245",
    journal = "Int. J. Mod. Phys. D",
    volume = "26",
    number = "14",
    pages = "1730024",
    year = "2017"
}

@article{Israel:1979wp,
    author = "Israel, W. and Stewart, J. M.",
    title = "{Transient relativistic thermodynamics and kinetic theory}",
    doi = "10.1016/0003-4916(79)90130-1",
    journal = "Annals Phys.",
    volume = "118",
    pages = "341--372",
    year = "1979"
}

@article{Maartens:1996vi,
    author = "Maartens, Roy",
    title = "{Causal thermodynamics in relativity}",
    eprint = "astro-ph/9609119",
    archivePrefix = "arXiv",
    month = "9",
    year = "1996"
}

@article{Pedrotti:2026ncd,
    author = "Pedrotti, Davide and Giar{\`e}, William and Cheng, Hanyu and Di Valentino, Eleonora",
    title = "{When, Why, and How CMB Compression Fails}",
    eprint = "2610.08728",
    archivePrefix = "arXiv",
    primaryClass = "astro-ph.CO",
    month = "10",
    year = "2026"
}

@article{Brieden:2022heh,
    author = "Brieden, Samuel and Gil-Mar\'\i{}n, H\'ector and Verde, Licia",
    title = "{A tale of two (or more) h's}",
    eprint = "2212.04522",
    archivePrefix = "arXiv",
    primaryClass = "astro-ph.CO",
    doi = "10.1088/1475-7516/2023/04/023",
    journal = "JCAP",
    volume = "04",
    pages = "023",
    year = "2023"
}

@article{Brout:2022vxf,
    author = "Brout, Dillon and others",
    title = "{The Pantheon+ Analysis: Cosmological Constraints}",
    eprint = "2202.04077",
    archivePrefix = "arXiv",
    primaryClass = "astro-ph.CO",
    doi = "10.3847/1538-4357/ac8e04",
    journal = "Astrophys. J.",
    volume = "938",
    number = "2",
    pages = "110",
    year = "2022"
}

@article{Moresco:2020fbm,
    author = "Moresco, Michele and Jimenez, Raul and Verde, Licia and Cimatti, Andrea and Pozzetti, Lucia",
    title = "{Setting the Stage for Cosmic Chronometers. II. Impact of Stellar Population Synthesis Models Systematics and Full Covariance Matrix}",
    eprint = "2003.07362",
    archivePrefix = "arXiv",
    primaryClass = "astro-ph.CO",
    doi = "10.3847/1538-4357/ab9eb0",
    journal = "Astrophys. J.",
    volume = "898",
    number = "1",
    pages = "82",
    year = "2020"
}

@article{Jimenez:2003iv,
    author = "Jimenez, Raul and Verde, Licia and Treu, Tommaso and Stern, Daniel",
    title = "{Constraints on the equation of state of dark energy and the Hubble constant from stellar ages and the CMB}",
    eprint = "astro-ph/0302560",
    archivePrefix = "arXiv",
    doi = "10.1086/376595",
    journal = "Astrophys. J.",
    volume = "593",
    pages = "622--629",
    year = "2003"
}

@article{Simon:2004tf,
    author = "Simon, Joan and Verde, Licia and Jimenez, Raul",
    title = "{Constraints on the redshift dependence of the dark energy potential}",
    eprint = "astro-ph/0412269",
    archivePrefix = "arXiv",
    doi = "10.1103/PhysRevD.71.123001",
    journal = "Phys. Rev. D",
    volume = "71",
    pages = "123001",
    year = "2005"
}

@article{Handley:2015vkr,
    author = "Handley, W. J. and Hobson, M. P. and Lasenby, A. N.",
    title = "{PolyChord: next-generation nested sampling}",
    eprint = "1506.00171",
    archivePrefix = "arXiv",
    primaryClass = "astro-ph.IM",
    doi = "10.1093/mnras/stv1911",
    journal = "Mon. Not. Roy. Astron. Soc.",
    volume = "453",
    number = "4",
    pages = "4385--4399",
    year = "2015"
}

@article{Trotta:2008qt,
    author = "Trotta, Roberto",
    title = "{Bayes in the sky: Bayesian inference and model selection in cosmology}",
    eprint = "0803.4089",
    archivePrefix = "arXiv",
    primaryClass = "astro-ph",
    doi = "10.1080/00107510802066753",
    journal = "Contemp. Phys.",
    volume = "49",
    pages = "71--104",
    year = "2008"
}

@article{Kass:1995loi,
    author = "Kass, Robert E. and Raftery, Adrian E.",
    title = "{Bayes Factors}",
    doi = "10.1080/01621459.1995.10476572",
    journal = "J. Am. Statist. Assoc.",
    volume = "90",
    number = "430",
    pages = "773--795",
    year = "1995"
}

@article{Akaike:1974vps,
    author = "Akaike, Hirotugu",
    title = "{A new look at the statistical model identification}",
    doi = "10.1109/TAC.1974.1100705",
    journal = "IEEE Trans. Automatic Control",
    volume = "19",
    pages = "716--723",
    year = "1974"
}

@article{Schwarz:1978tpv,
    author = "Schwarz, Gideon",
    title = "{Estimating the Dimension of a Model}",
    doi = "10.1214/aos/1176344136",
    journal = "Annals Statist.",
    volume = "6",
    pages = "461--464",
    year = "1978"
}

@article{vanderWesthuizen:2025mnw,
    author = "van der Westhuizen, Marcel and Abebe, Amare and Di Valentino, Eleonora",
    title = "{II. Non-linear interacting dark energy: Analytical solutions and theoretical pathologies}",
    eprint = "2509.04494",
    archivePrefix = "arXiv",
    primaryClass = "gr-qc",
    doi = "10.1016/j.dark.2025.102120",
    journal = "Phys. Dark Univ.",
    volume = "50",
    pages = "102120",
    year = "2025"
}

@article{Kunz:2007rk,
    author = "Kunz, Martin",
    title = "{The dark degeneracy: On the number and nature of dark components}",
    eprint = "astro-ph/0702615",
    archivePrefix = "arXiv",
    journal = "Phys. Rev. D",
    volume = "80",
    pages = "123001",
    year = "2009"
}

@article{Riess:1998cb,
    author = "Riess, Adam G. and others",
    collaboration = "Supernova Search Team",
    title = "{Observational evidence from supernovae for an accelerating universe and a cosmological constant}",
    eprint = "astro-ph/9805201",
    archivePrefix = "arXiv",
    journal = "Astron. J.",
    volume = "116",
    pages = "1009--1038",
    doi = "10.1086/300499",
    year = "1998"
}

@article{Perlmutter:1998np,
    author = "Perlmutter, S. and others",
    collaboration = "Supernova Cosmology Project",
    title = "{Measurements of $\Omega$ and $\Lambda$ from 42 High Redshift Supernovae}",
    eprint = "astro-ph/9812133",
    archivePrefix = "arXiv",
    journal = "Astrophys. J.",
    volume = "517",
    pages = "565--586",
    doi = "10.1086/307221",
    year = "1999"
}

@article{Bertone:2004pz,
    author = "Bertone, Gianfranco and Hooper, Dan and Silk, Joseph",
    title = "{Particle dark matter: Evidence, candidates and constraints}",
    eprint = "hep-ph/0404175",
    archivePrefix = "arXiv",
    journal = "Phys. Rept.",
    volume = "405",
    pages = "279--390",
    doi = "10.1016/j.physrep.2004.08.031",
    year = "2005"
}

@article{Copeland:2006wr,
    author = "Copeland, Edmund J. and Sami, M. and Tsujikawa, Shinji",
    title = "{Dynamics of dark energy}",
    eprint = "hep-th/0603057",
    archivePrefix = "arXiv",
    journal = "Int. J. Mod. Phys. D",
    volume = "15",
    pages = "1753--1936",
    doi = "10.1142/S021827180600942X",
    year = "2006"
}

@article{Weinberg:1988cp,
    author = "Weinberg, Steven",
    title = "{The Cosmological Constant Problem}",
    journal = "Rev. Mod. Phys.",
    volume = "61",
    pages = "1--23",
    doi = "10.1103/RevModPhys.61.1",
    year = "1989"
}

@article{Zlatev:1998tr,
    author = "Zlatev, Ivaylo and Wang, Li-Min and Steinhardt, Paul J.",
    title = "{Quintessence, cosmic coincidence, and the cosmological constant}",
    eprint = "astro-ph/9807002",
    archivePrefix = "arXiv",
    journal = "Phys. Rev. Lett.",
    volume = "82",
    pages = "896--899",
    doi = "10.1103/PhysRevLett.82.896",
    year = "1999"
}

@article{DiValentino:2021izs,
    author = "Di Valentino, Eleonora and Mena, Olga and Pan, Supriya and Visinelli, Luca and Yang, Weiqiang and Melchiorri, Alessandro and Mota, David F. and Riess, Adam G. and Silk, Joseph",
    title = "{In the realm of the Hubble tension---a review of solutions}",
    eprint = "2103.01183",
    archivePrefix = "arXiv",
    journal = "Class. Quant. Grav.",
    volume = "38",
    pages = "153001",
    doi = "10.1088/1361-6382/ac086d",
    year = "2021"
}

@article{Perivolaropoulos:2021jda,
    author = "Perivolaropoulos, Leandros and Skara, Foteini",
    title = "{Challenges for $\Lambda$CDM: An update}",
    eprint = "2105.05208",
    archivePrefix = "arXiv",
    journal = "New Astron. Rev.",
    volume = "95",
    pages = "101659",
    doi = "10.1016/j.newar.2022.101659",
    year = "2022"
}

@article{Abdalla:2022yfr,
    author = "Abdalla, Elcio and others",
    title = "{Cosmology intertwined: A review of the particle physics, astrophysics, and cosmology associated with the cosmological tensions and anomalies}",
    eprint = "2203.06142",
    archivePrefix = "arXiv",
    journal = "JHEAp",
    volume = "34",
    pages = "49--211",
    doi = "10.1016/j.jheap.2022.04.002",
    year = "2022"
}

@article{DESI:2025fii,
    author = "Lodha, K. and others",
    collaboration = "DESI",
    title = "{Extended Dark Energy analysis using DESI DR2 BAO measurements}",
    eprint = "2503.14743",
    archivePrefix = "arXiv",
    year = "2025"
}

@article{Wetterich:1994bg,
    author = "Wetterich, C.",
    title = "{The Cosmon model for an asymptotically vanishing time dependent cosmological `constant'}",
    eprint = "hep-th/9408025",
    archivePrefix = "arXiv",
    journal = "Astron. Astrophys.",
    volume = "301",
    pages = "321--328",
    year = "1995"
}

@article{Amendola:1999er,
    author = "Amendola, Luca",
    title = "{Coupled quintessence}",
    eprint = "astro-ph/9908023",
    archivePrefix = "arXiv",
    journal = "Phys. Rev. D",
    volume = "62",
    pages = "043511",
    doi = "10.1103/PhysRevD.62.043511",
    year = "2000"
}

@article{Wang:2016lxa,
    author = "Wang, B. and Abdalla, E. and Atrio-Barandela, F. and Pav{\'o}n, D.",
    title = "{Dark Matter and Dark Energy Interactions: Theoretical Challenges, Cosmological Implications and Observational Signatures}",
    eprint = "1603.08299",
    archivePrefix = "arXiv",
    journal = "Rept. Prog. Phys.",
    volume = "79",
    pages = "096901",
    doi = "10.1088/0034-4885/79/9/096901",
    year = "2016"
}

@article{Bolotin:2013jpa,
    author = "Bolotin, Yu. L. and Kostenko, A. and Lemets, O. A. and Yerokhin, D. A.",
    title = "{Cosmological Evolution With Interaction Between Dark Energy And Dark Matter}",
    eprint = "1310.0085",
    archivePrefix = "arXiv",
    journal = "Int. J. Mod. Phys. D",
    volume = "24",
    pages = "1530007",
    doi = "10.1142/S0218271815300074",
    year = "2014"
}

@article{DiValentino:2017iww,
    author = "Di Valentino, Eleonora and Melchiorri, Alessandro and Mena, Olga",
    title = "{Can interacting dark energy solve the $H_0$ tension?}",
    eprint = "1704.08342",
    archivePrefix = "arXiv",
    journal = "Phys. Rev. D",
    volume = "96",
    pages = "043503",
    doi = "10.1103/PhysRevD.96.043503",
    year = "2017"
}

@article{Yang:2018euj,
    author = "Yang, Weiqiang and Pan, Supriya and Di Valentino, Eleonora and Nunes, Rafael C. and Vagnozzi, Sunny and Mota, David F.",
    title = "{Tale of stable interacting dark energy, observational signatures, and the $H_0$ tension}",
    eprint = "1805.08252",
    archivePrefix = "arXiv",
    journal = "JCAP",
    volume = "09",
    pages = "019",
    doi = "10.1088/1475-7516/2018/09/019",
    year = "2018"
}

@article{DiValentino:2019ffd,
    author = "Di Valentino, Eleonora and Melchiorri, Alessandro and Mena, Olga and Vagnozzi, Sunny",
    title = "{Interacting dark energy in the early 2020s: A promising solution to the $H_0$ and cosmic shear tensions}",
    eprint = "1908.04281",
    archivePrefix = "arXiv",
    journal = "Phys. Dark Univ.",
    volume = "30",
    pages = "100666",
    doi = "10.1016/j.dark.2020.100666",
    year = "2020"
}

@article{Pan:2019gop,
    author = "Pan, Supriya and Yang, Weiqiang and Di Valentino, Eleonora and Saridakis, Emmanuel N. and Chakraborty, Subenoy",
    title = "{Interacting scenarios with dynamical dark energy: Observational constraints and alleviation of the $H_0$ tension}",
    eprint = "1907.07540",
    archivePrefix = "arXiv",
    journal = "Phys. Rev. D",
    volume = "100",
    pages = "103520",
    doi = "10.1103/PhysRevD.100.103520",
    year = "2019"
}

@article{Giare:2024smz,
    author = "Giar{\`e}, William and Sabogal, Miguel A. and Nunes, Rafael C. and Di Valentino, Eleonora",
    title = "{Interacting Dark Energy after DESI Baryon Acoustic Oscillation Measurements}",
    eprint = "2404.15232",
    archivePrefix = "arXiv",
    journal = "Phys. Rev. Lett.",
    volume = "133",
    pages = "251003",
    doi = "10.1103/PhysRevLett.133.251003",
    year = "2024"
}

@article{Silva:2025hxw,
    author = "Silva, Emanuelly and Sabogal, Miguel A. and Scherer, Mateus and Nunes, Rafael C. and Di Valentino, Eleonora and Kumar, Suresh",
    title = "{New constraints on interacting dark energy from DESI DR2 BAO observations}",
    eprint = "2503.23225",
    archivePrefix = "arXiv",
    journal = "Phys. Rev. D",
    volume = "111",
    pages = "123511",
    doi = "10.1103/qqc6-76z4",
    year = "2025"
}

@article{Shah:2025ayl,
    author = "Shah, Rahul and Mukherjee, Purba and Pal, Supratik",
    title = "{Interacting dark sectors in light of DESI DR2}",
    eprint = "2503.21652",
    archivePrefix = "arXiv",
    journal = "Mon. Not. Roy. Astron. Soc.",
    volume = "542",
    pages = "2936--2942",
    doi = "10.1093/mnras/staf1442",
    year = "2025"
}

@article{Pan:2025qwy,
    author = "Pan, Supriya and Paul, Sivasish and Saridakis, Emmanuel N. and Yang, Weiqiang",
    title = "{Interacting dark energy after DESI DR2: A challenge for $\Lambda$CDM paradigm?}",
    eprint = "2504.00994",
    archivePrefix = "arXiv",
    journal = "Phys. Rev. D",
    volume = "113",
    pages = "023515",
    doi = "10.1103/5y21-k39n",
    year = "2026"
}

@article{Li:2026xaz,
    author = "Li, Tian-Nuo and Giar{\`e}, William and Du, Guo-Hong and Li, Yun-He and Di Valentino, Eleonora and Zhang, Jing-Fei and Zhang, Xin",
    title = "{Robust Preference for Dark Sector Interactions}",
    eprint = "2601.07361",
    archivePrefix = "arXiv",
    year = "2026"
}

@article{Yang:2026vkc,
    author = "Yang, Weiqiang and Zhang, Sibo and Pan, Supriya and Paliathanasis, Andronikos and Saridakis, Emmanuel N.",
    title = "{Beyond dynamical dark energy: the role of dark sector interactions after DESI DR2}",
    eprint = "2608.21938",
    archivePrefix = "arXiv",
    year = "2026"
}

@article{Neumann:2026qpq,
    author = "Neumann, Gerald and Videla, Nelson and Araya, Dorian",
    title = "{Cosmological evolution of interacting dark energy with a Chevallier-Polarski-Linder equation of state}",
    eprint = "2604.22970",
    archivePrefix = "arXiv",
    journal = "Phys. Rev. D",
    volume = "114",
    pages = "063508",
    doi = "10.1103/4l7f-jqhj",
    year = "2026"
}

@article{Petri:2025swg,
    author = "Petri, Vitor and Marra, Valerio and von Marttens, Rodrigo",
    title = "{Dark degeneracy in DESI DR2 data: Interacting or evolving dark energy?}",
    eprint = "2508.17955",
    archivePrefix = "arXiv",
    journal = "Phys. Rev. D",
    volume = "113",
    pages = "023504",
    doi = "10.1103/3k93-p1n8",
    year = "2026"
}

@article{Blumenthal:1984bp,
    author = "Blumenthal, George R. and Faber, S. M. and Primack, Joel R. and Rees, Martin J.",
    editor = "Srednicki, M. A.",
    title = "{Formation of Galaxies and Large Scale Structure with Cold Dark Matter}",
    reportNumber = "SLAC-PUB-3307",
    doi = "10.1038/311517a0",
    journal = "Nature",
    volume = "311",
    pages = "517--525",
    year = "1984"
}

@article{Yang:2025boq,
    author = "Yang, Yupeng and Dai, Xinyi and Wang, Yicheng",
    title = "{New cosmological constraints on the evolution of dark matter energy density}",
    eprint = "2505.09879",
    archivePrefix = "arXiv",
    journal = "Phys. Rev. D",
    volume = "111",
    pages = "103534",
    doi = "10.1103/8ync-vrtz",
    year = "2025"
}

@article{Murphy:1973zz,
    author = "Murphy, G. L.",
    title = "{Big-bang model without singularities}",
    journal = "Phys. Rev. D",
    volume = "8",
    pages = "4231--4233",
    doi = "10.1103/PhysRevD.8.4231",
    year = "1973"
}

@article{Padmanabhan:1987dg,
    author = "Padmanabhan, T. and Chitre, S. M.",
    title = "{Viscous universes}",
    journal = "Phys. Lett. A",
    volume = "120",
    pages = "433--436",
    doi = "10.1016/0375-9601(87)90104-6",
    year = "1987"
}

@article{Zimdahl:1996ka,
    author = "Zimdahl, Winfried",
    title = "{Bulk viscous cosmology}",
    eprint = "astro-ph/9601189",
    archivePrefix = "arXiv",
    journal = "Phys. Rev. D",
    volume = "53",
    pages = "5483--5493",
    doi = "10.1103/PhysRevD.53.5483",
    year = "1996"
}

@article{Fabris:2005ts,
    author = "Fabris, Julio Cesar and Goncalves, S. V. B. and de Sa Ribeiro, R.",
    title = "{Bulk viscosity driving the acceleration of the Universe}",
    eprint = "astro-ph/0503362",
    archivePrefix = "arXiv",
    journal = "Gen. Rel. Grav.",
    volume = "38",
    pages = "495--506",
    doi = "10.1007/s10714-006-0236-y",
    year = "2006"
}

@article{Colistete:2007xi,
    author = "Colistete, R. and Fabris, J. C. and Tossa, J. and Zimdahl, W.",
    title = "{Bulk Viscous Cosmology}",
    eprint = "0706.4086",
    archivePrefix = "arXiv",
    journal = "Phys. Rev. D",
    volume = "76",
    pages = "103516",
    doi = "10.1103/PhysRevD.76.103516",
    year = "2007"
}

@article{Avelino:2008ph,
    author = "Avelino, Arturo and Nucamendi, Ulises",
    title = "{Can a matter-dominated model with constant bulk viscosity drive the accelerated expansion of the universe?}",
    eprint = "0811.3253",
    archivePrefix = "arXiv",
    journal = "JCAP",
    volume = "04",
    pages = "006",
    doi = "10.1088/1475-7516/2009/04/006",
    year = "2009"
}

@article{Gagnon:2011id,
    author = "Gagnon, Jean-Sebastien and Lesgourgues, Julien",
    title = "{Dark goo: Bulk viscosity as an alternative to dark energy}",
    eprint = "1107.1503",
    archivePrefix = "arXiv",
    journal = "JCAP",
    volume = "09",
    pages = "026",
    doi = "10.1088/1475-7516/2011/09/026",
    year = "2011"
}

@article{Yang:2019qza,
    author = "Yang, Weiqiang and Pan, Supriya and Di Valentino, Eleonora and Paliathanasis, Andronikos and Lu, Jianbo",
    title = "{Challenging bulk viscous unified scenarios with cosmological observations}",
    eprint = "1906.04162",
    archivePrefix = "arXiv",
    journal = "Phys. Rev. D",
    volume = "100",
    pages = "103518",
    doi = "10.1103/PhysRevD.100.103518",
    year = "2019"
}

@article{Blas:2015tla,
    author = "Blas, Diego and Floerchinger, Stefan and Garny, Mathias and Tetradis, Nikolaos and Wiedemann, Urs Achim",
    title = "{Large scale structure from viscous dark matter}",
    eprint = "1507.06665",
    archivePrefix = "arXiv",
    journal = "JCAP",
    volume = "11",
    pages = "049",
    doi = "10.1088/1475-7516/2015/11/049",
    year = "2015"
}

@article{Atreya:2017pny,
    author = "Atreya, Abhishek and Bhatt, Jitesh R. and Mishra, Arvind",
    title = "{Viscous Self Interacting Dark Matter and Cosmic Acceleration}",
    eprint = "1709.02163",
    archivePrefix = "arXiv",
    journal = "JCAP",
    volume = "02",
    pages = "024",
    doi = "10.1088/1475-7516/2018/02/024",
    year = "2018"
}

@article{Anand:2017wsj,
    author = "Anand, Sampurn and Chaubal, Prakrut and Mazumdar, Arindam and Mohanty, Subhendra",
    title = "{Cosmic viscosity as a remedy for tension between PLANCK and LSS data}",
    eprint = "1708.07030",
    archivePrefix = "arXiv",
    journal = "JCAP",
    volume = "11",
    pages = "005",
    doi = "10.1088/1475-7516/2017/11/005",
    year = "2017"
}

@article{Elizalde:2020mfs,
    author = "Elizalde, Emilio and Khurshudyan, Martiros and Odintsov, Sergei D. and Myrzakulov, Ratbay",
    title = "{Analysis of the $H_0$ tension problem in the Universe with viscous dark fluid}",
    eprint = "2006.01879",
    archivePrefix = "arXiv",
    journal = "Phys. Rev. D",
    volume = "102",
    pages = "123501",
    doi = "10.1103/PhysRevD.102.123501",
    year = "2020"
}

@article{Velten:2025gub,
    author = "Velten, Hermano and Iania, William",
    title = "{Bulk viscosity from early-time thermalization of cosmic fluids in light of DESI DR2 data}",
    eprint = "2509.05148",
    archivePrefix = "arXiv",
    journal = "Phys. Dark Univ.",
    volume = "52",
    pages = "102278",
    doi = "10.1016/j.dark.2026.102278",
    year = "2026"
}

@article{Villalobos:2025mdk,
    author = "Villalobos, R. Noem{\'\i} and V{\'a}squez, Yerko and Cruz, Norman and L{\'o}pez-Caraballo, Carlos H.",
    title = "{Bulk viscous cosmological models with a cosmological constant: Observational constraints}",
    eprint = "2508.11614",
    archivePrefix = "arXiv",
    journal = "Astron. Astrophys.",
    volume = "708",
    pages = "A344",
    doi = "10.1051/0004-6361/202556883",
    year = "2026"
}

@article{Hernandez-Almada:2020ulm,
    author = "Hern{\'a}ndez-Almada, A. and Garc{\'\i}a-Aspeitia, Miguel A. and Maga{\~n}a, Juan and Motta, V.",
    title = "{Stability analysis and constraints on interacting viscous cosmology}",
    eprint = "2001.08667",
    archivePrefix = "arXiv",
    journal = "Phys. Rev. D",
    volume = "101",
    pages = "063516",
    doi = "10.1103/PhysRevD.101.063516",
    year = "2020"
}

\end{document}